\documentclass[11pt,a4paper]{article} 
\usepackage[margin=2.5cm]{geometry} 
\usepackage{setspace} 
\usepackage{enumitem} 
\usepackage{parskip} 
\usepackage{microtype} 
\usepackage{authblk}
\usepackage{amssymb}
\usepackage{amsmath}
\usepackage{mathrsfs}
\usepackage{url} 
\usepackage{graphicx}
\usepackage{natbib}

\usepackage{siunitx}
\usepackage{placeins}

\usepackage{gensymb}

\newcommand*{\Rey}{\mathinner{\mathnormal{R\mkern -1mu e}}}

\title{Experiments and theory of flow in a highly deformable microfluidic channel}

\author{Adam Maneely$^1$, %\aff{1},
Charlotte Sancier$^2$, %\aff{2}, 
Finn Box$^1$, %\aff{1},
Oliver E. Jensen$^3$ %\aff{3},
and Draga Pihler-Puzovi\'{c}$^1$ %\aff{1}
}

 \affil{
 $^1$ Physics of Fluids \& Soft Matter, Department of Physics \& Astronomy and Manchester Centre for Nonlinear Dynamics, University of Manchester, Manchester M13 9PL, UK
 \\%\aff{2} 
 $^2$ Oxford Centre for Industrial and Applied Mathematics, Mathematical Institute, 
University of Oxford, Andrew Wiles Building, Radcliffe Observatory Quarter,
Woodstock Road, Oxford OX2 6GG, UK
 \\%\aff{3}
 $^3$ Department of Mathematics and Manchester Centre for Nonlinear Dynamics, University of Manchester, Manchester M13 9PL, UK}

\begin{document}
\maketitle

\begin{abstract}
Soft microfluidic channels offer opportunities for passive flow control by exploiting the coupling between fluid pressure and deformation of compliant boundaries. Predicting their response, however, requires accounting for the interplay between wall mechanics and the surrounding hydraulic circuit. Here, we investigate viscous flow through a long, shallow microfluidic channel bounded by a thin elastic membrane undergoing deformations from opposite-wall contact to strong inflation, with deflections much larger than the undeformed channel depth. Fabrication invariably introduces membrane prestress, which governs the response at small deformations, while stretching-induced tension and constitutive nonlinearities become important at finite strains. We characterise the membrane through hydrostatic inflation and deflation experiments and develop a neo-Hookean model accounting for biaxial prestress that accurately reproduces the measured deformation. The membrane model is coupled with lubrication theory to obtain a reduced-order description of fluid–structure interaction under imposed flow. By varying the downstream hydrostatic pressure, we control the initial degree of channel collapse or inflation and examine its effect on the pressure-drop–flow-rate relationship. For initially collapsed configurations, the pressure drop varies non-monotonically with flow rate, decreasing over an intermediate range as increasing fluid pressure opens the membrane and sharply reduces hydraulic resistance. By contrast, when initially inflated, the channel maintains a monotonic pressure-drop–flow-rate relationship. Excellent agreement is obtained between theory and experiment across these distinct deformation regimes. Without additional fitting parameters beyond independently measured membrane properties, the model reproduces the experimental pressure–flow measurements and reveals how downstream deflation and hydraulic conditions control channel resistance.

\end{abstract}

% \begin{keywords}
% fluid–structure interaction, soft microfluidics, elastohydrodynamics, compliant channels, passive flow control %\end{keywords}

\section{Introduction}\label{Introduction}

Confined flows in deformable conduits arise in a wide range of physical contexts, from physiological flows through blood vessels and airways \citep{Heil2011} and core–annular flows used to reduce frictional losses in industrial pipeline transport \citep{Ball_Balmforth_Delfel_MacKenzie_Martinez_2026},
to biomimetic microfluidic devices with embedded compliant components or fabricated from soft materials such as hydrogels~\citep{Bennet2021, https://doi.org/10.1002/admt.202401468}. In these flows, the fluid pressure deforms the conduit, thereby altering its hydraulic resistance and changing the pressure distribution. Such fluid--structure interactions can give rise to complex relationships between flow rate and pressure drop across the system, and have been proposed as a means of achieving passive flow control without the need for external regulation~\citep{Christov2021}.   Examples include channels with a thin elastic wall under compressive stress, where snap-through instability produces an abrupt change in channel geometry above a critical flow rate \citep{Gomez2017}; gap flows beneath a confined elastomer, where the streamwise pressure gradient shears the elastomer towards the downstream boundary, causing a build up of material that progressively occludes the channel until the flow is choked \citep{Melvin2025}; and flows on either side of an elastic diaphragm, where flow-induced vibrations convert a steady input into an oscillatory flow \citep{Xia2017}. 
The design of microfluidic channels with specific flow characteristics in particular requires mathematical models capable of quantitatively predicting the resulting flow~\citep{Gervais2006, Cheung2012, Wang2019, hcfn-z67n}. However, while models are commonly validated against experimental measurements of the pressure-drop--flow-rate relationship, their predictions of the underlying elastic deformation have received considerably less experimental validation.

In microfluidics, soft-walled channels commonly have rectangular geometries because of their relative ease of fabrication~\citep{Stone2004}. 
They are typically long and shallow, which provides a separation of length scales that allows the axial viscous flow to be described using lubrication theory~\citep{Christov2018}. 
Such channels are particularly sensitive to wall deformations because their hydraulic resistance scales with the inverse cube of the channel depth~\citep{Bruus2007-rc}. 
Consequently, even relatively small wall deformations can substantially alter the hydraulic resistance of the channel~\citep{Gervais2006}.

Microfluidic channels containing an elastic wall typically demonstrate enhanced conductance relative to their rigid counterparts, as the pressure tends to increase the channel cross-sectional area. Early studies of this system, such as that of \citet{Gervais2006}, coupled the lubrication equations to a simplified description of the wall elasticity, assuming a parabolic deformation profile and a linear relationship between stress and displacement. Such models show excellent agreement with experimental measurements and have been used, for example, to predict pressure evolution along the channel over a range of flow rates \citep{Hardy2009}. However, they also rely on \textit{ad hoc} fitting parameters. By contrast, \citet{Christov2018} derived a rational model that coupled the lubrication equations to Kirchhoff–Love plate theory, assuming small deformation of the soft wall from the flat undeformed state. They showed that, when the outlet pressure is zero, the flow rate is a quartic polynomial in the pressure drop along the channel. The modelling framework was subsequently extended to describe unsteady flows in soft microfluidic channels, including the transient response during start-up~\citep{MartinezCalvo2019} and relaxation dynamics following a change in pressure~\citep{Guyard2022}. These studies represent exciting first steps towards a dynamical description of compliant networks, but many open questions remain even for simple microfluidic geometries, such as a straight channel bounded by an elastic wall.

For example, the mechanical properties of the soft wall can strongly influence its deformation and, consequently, the hydraulic resistance of the channel. For thin elastic walls, \citet{Raj2016} employed a ``bulge model'', commonly used to determine the constitutive properties of membranes under stretching~\citep{Vlassak_Nix_1992}. The resulting cubic relationship between pressure and maximum wall deflection yields a quartic polynomial relationship between flow rate and pressure drop that differs from the bending-dominated case considered by \citet{Christov2018}. At the other end of the spectrum, \citet{Wang2019} considered a microfluidic channel with a thick elastic wall, obtaining yet another quartic relationship between flow rate and pressure drop. Beyond the wall geometry, its constitutive behaviour can also play an important role, as soft materials used in microfluidic channels often exhibit non-Hookean responses. This has motivated fluid–structure interaction studies that incorporate nonlinear constitutive wall models~\citep{Chakraborty2012}. Such effects become particularly important when wall deformations span a broad range of magnitudes, both spatially within the channel and as the operating parameters are varied, yet this large-deformation regime remains comparatively unexplored.

The elastic wall may also be prestressed before fluid is introduced into the microfluidic device, often as a consequence of the manufacturing process. For example, soft-walled channels are typically fabricated from polymeric solutions whose solidification is accelerated by heating, while subsequent mechanical detachment from substrates with different thermal expansion coefficients can introduce residual stresses into the wall~\citep{Pane2008, li2023swelling}. For thin, pretensioned membranes, this effect can be particularly important because their negligible bending stiffness means that the small-deflection response is governed primarily by the balance between pretension and pressure~\citep{Anand2020}. Stretching effects become significant only once the induced tension becomes comparable to the initial pretension. Importantly, pretension can act not only across the channel width but also along the direction of flow. The role of such longitudinal tension has been examined in different configurations, including collapsible-channel flows~\citep{luo1995numerical, 10.1098/rspa.2014.0015} and viscous flow beneath an elastic sheet~\citep{peng2020viscous}, where it introduces a streamwise restoring force associated with the curvature of the compliant boundary, effectively stiffening the wall against pressure-induced deformation.

Although they typically operate in a different flow regime, soft microfluidic channels can be regarded as miniaturised versions of the Starling resistor: an elastic tube connected at both ends to rigid tubing and enclosed within a pressure-controlled chamber \citep{https://doi.org/10.1113/jphysiol.1912.sp001511, Grotberg2004, Wellman2014, Pinsky2024}. Varying the external pressure inflates or collapses the elastic section of the resistor, thereby providing a tunable hydraulic resistance. This highlights a key distinction between rigid and soft conduits: in elastic-walled microfluidic channels, the flow rate depends not only on the pressure drop along the channel, but also on the local transmural pressure, defined as the pressure difference between the internal and external pressures. Furthermore, microfluidic channels typically form part of a larger flow circuit, with rigid tubing connected to the inlet and outlet of the channel. The influence of these rigid sections is therefore difficult to eliminate when considering the behaviour of the compliant channel itself. For example, the resistance of the downstream tubing increases the outlet pressure, thereby increasing the transmural pressure, opening the compliant channel and reducing its hydraulic resistance. Indeed, studies of Starling resistors have shown that the characteristic pressure-drop--flow-rate response of collapsible tubes can change substantially depending on the boundary conditions imposed on the system~\citep{Conrad1969, 10.1115/1.3426281, BERTRAM2000}. In particular, changes in the upstream, downstream or external pressure alter the transmural pressure and hence the degree of collapse, so that the same overall pressure drop need not correspond to the same flow rate. This can lead to phenomena such as flow limitation, whereby, once the channel is sufficiently collapsed, increasing the driving pressure produces little additional increase in flow rate.

In the present study, we show experimentally and theoretically how the interplay between large membrane deformations and downstream hydraulic conditions gives rise to a non-monotonic pressure-drop--flow-rate response in a soft microfluidic channel. We consider a long, shallow microchannel of initially rectangular cross-section, bounded above by a thin membrane and connected to rigid tubing at its inlet and outlet. We explore a broader range of membrane deformations than typically considered for similar geometries, such that the membrane response transitions from being dominated by prestress at small deformations to stretching-induced tension and constitutive nonlinearities at larger deformations. In \S~\ref{methodology}, we experimentally investigate this system from strong collapse to large inflation, with deflections much greater than the undeformed channel depth, while varying the downstream hydraulic conditions. In \S~\ref{Model}, we develop a model coupling lubrication theory to a neo-Hookean description of a biaxially prestressed membrane, accounting for streamwise tension and opposite-wall contact when the deflated membrane touches the rigid bottom wall of the channel. In \S~\ref{Results}, the model is tested against experimental measurements of both the membrane deformation and the flow response across these configurations, showing excellent agreement. The model also captures the observed non-monotonic relationship between pressure drop and flow rate and reveals how this response changes with the initial degree of channel collapse. Our conclusions are presented in \S~\ref{Conclusions}.

\section{Experiments}\label{methodology}

\subsection{Microfluidic Channel}
\label{section: 2.1. Microfluidic Channel}

\begin{figure}
  \centerline{\includegraphics[width=1\textwidth]{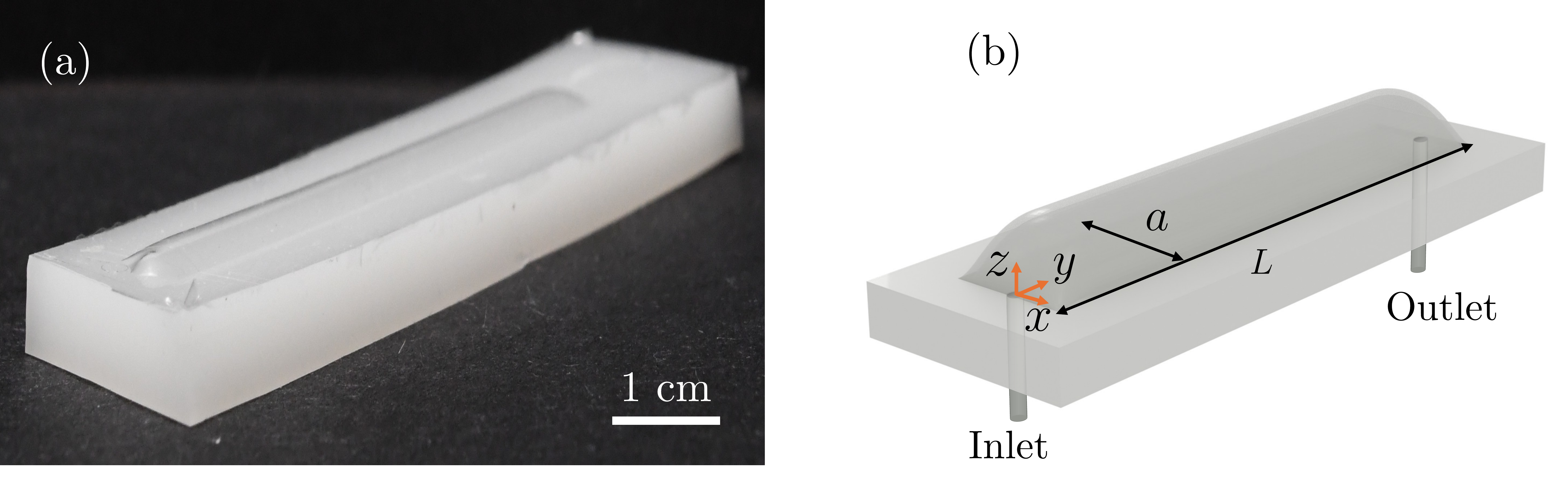}}% Images in 100% size
  \caption{(a) Photograph of the microfluidic channel with the membrane inflated. (b) A diagram of the microfluidic channel from a). 
  }
\label{fig: Chip Image}
\end{figure}

The microchannels used in experiments were fabricated from polydimethylsiloxane (PDMS; Sylgard 184, Dow), mixed with 0.2\% titanium dioxide by weight to render the channels opaque. A representative microchannel and a schematic of its geometry are shown in Figures~\ref{fig: Chip Image}(a) and \ref{fig: Chip Image}(b) respectively. It consisted of a straight segment of length $L$ = \SI{5.00\pm0.04}{\centi\meter}, width $a$ = \SI{5.00\pm0.03}{\milli\meter}, and undeformed depth (indicated in the inset to Figure \ref{fig: Membrane Profile Setup}(a)) of $h_0$ = \SI{99.96\pm2.38}{\micro\meter}, topped with a PDMS membrane of thickness $t$ =\SI{27\pm 0.2}{\micro\meter}. The base and side walls were approximately \SI{2}{\milli\meter} thick. The channel base was fabricated by mixing PDMS monomer and cross-linker in a 10:1 mass ratio, degassing the mixture under vacuum, casting it into a mould, and curing it in an oven at \SI{85}{\celsius} for 105 minutes before removing it from the mould. The thin membrane was produced by spin-coating the same mixture onto a Perspex disc at 1000 rpm using a SPS Polos SPIN200 spin coater and curing it under the same conditions. The two parts of the channel were then plasma-treated and bonded together while the membrane was still attached to the Perpex disc to form the completed channel. Finally, the structure was peeled off the disc. This, as well as the thermal stresses during membrane  cooling, led to the membrane being prestressed before any fluid injection.  

In all experiments, the working fluid was a perfluoropolyether (Galden HT-135 , Kurt J Lesker Company), because it has a higher wettability on the hydrophobic PDMS than water. Its density is $\rho = $ \SI{1.72}{\gram.\centi\meter^{-3}} and kinematic viscosity is $\nu$ = 1.00~cSt, as stated by the supplier.

\subsection{Membrane profile measurements}\label{Membrane Profile Measurements}

\begin{figure}
  \centerline{\includegraphics[width=1\textwidth]{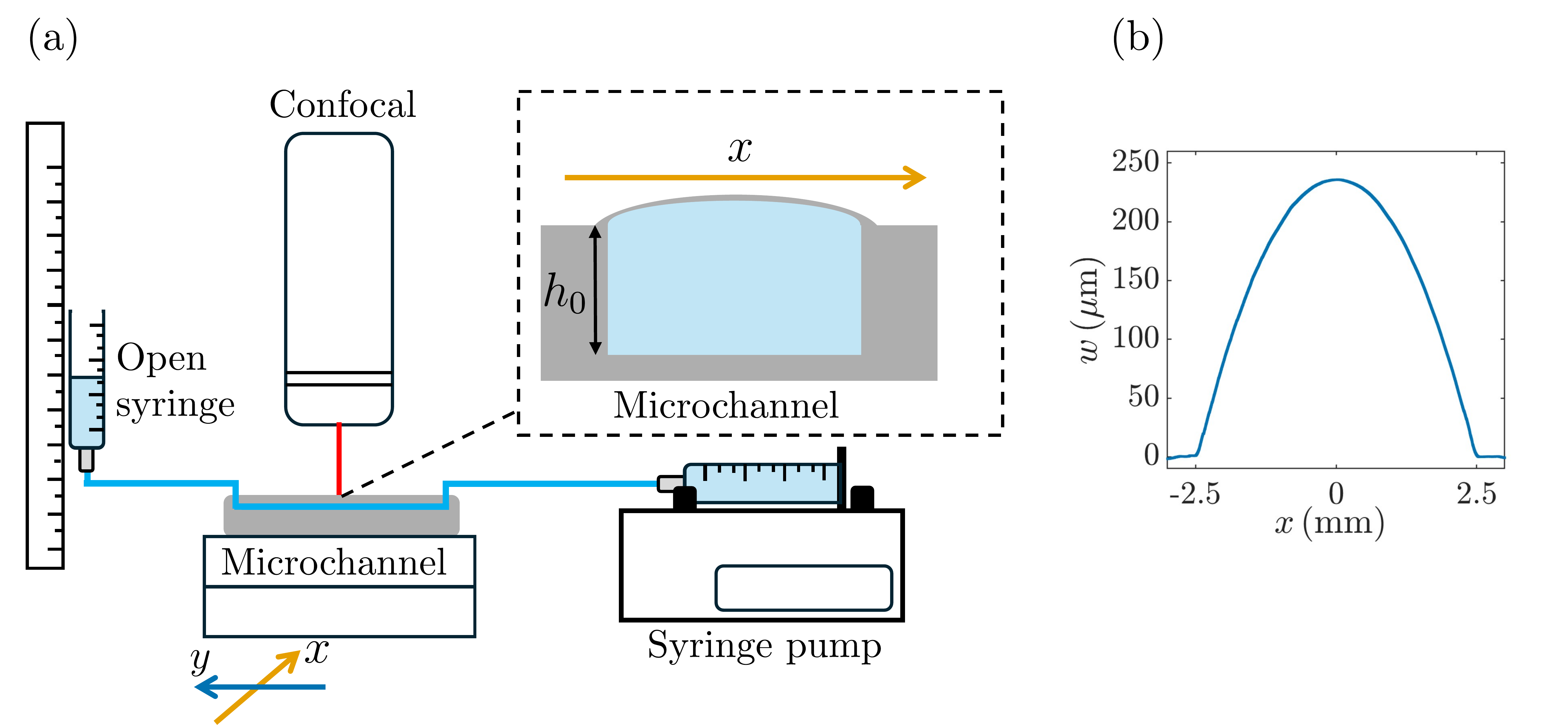}}% Images in 100% size
  \caption{
  (a) A diagram of the experimental setup used for measuring the membrane profiles at different transmural pressures. 
  The inset shows a cross-sectional view of the microfluidic channel with inflated membrane. 
  (b) Example of a measured membrane deflection profile across the channel, acquired at a transmural pressure of $\mathrm{4.3\,mbar}$.
  }
\label{fig: Membrane Profile Setup}
\end{figure}

The elastic properties of the channel membrane were measured in inflation experiments, often referred to as a blister test and shown schematically in Figure~\ref{fig: Membrane Profile Setup}(a). The channel was placed with the membrane facing upwards on a pair of motorized translation stages (Thorlabs Z825B), providing a $\mathrm{25\,mm}$ travel range along two orthogonal horizontal directions, a positional accuracy of \SI{40}{\micro\meter}, and a minimum translation speed of \SI{0.05}{\milli\meter\per\second}. A  confocal sensor (\mbox{Micro-Epsilon} \mbox{IFS2405-3}), connected to a  confocal controller (\mbox{Micro-Epsilon} IFC2421), was positioned directly above and was used to measure the distance to the channel surface with an accuracy of \SI{0.6}{\micro\meter}. Before each experiment, the channel was manually aligned so that its principal directions coincided with those of the motorized translation stages to within 2\degree. The confocal device was then 
laterally aligned with either the left or right side of the membrane so that its profiles in the cross-channel direction could be measured. 

One end of the channel was connected to an open-topped syringe, whose vertical displacement was measured against a graduated scale with a resolution of \SI{0.5}{\milli\meter}~(Figure~\ref{fig: Membrane Profile Setup}(a)). The other end of the channel was connected to a syringe pump levelled with the channel and filled with perfluorinated fluid, which was used to prime the channel and the open-topped syringe, ensuring bubble-free filling of the system. Varying the height of the open-topped syringe relative to the channel generated a hydrostatic pressure head and hence a transmural pressure (the difference between the internal and external channel pressures), causing the membrane to inflate or deflate.
Experiments were performed over a hydrostatic pressure range of -50~mbar to +100~mbar in increments of 15~mbar. An additional set of eight measurements was acquired at low transmural pressures between -0.5~mbar and 0.5~mbar to characterise the membrane deformation in the small-pressure regime. At each pressure, the membrane profile across the channel was measured by scanning the channel beneath the confocal microscope using the motorized translation stages at a speed of \SI{0.08}{\milli\meter\per\second}.  Figure~\ref{fig: Membrane Profile Setup}(b) shows a representative measurement of the membrane deflection as a function of cross-channel coordinate at $y =$ \SI{2.5}{\centi\meter} from the upstream end and a transmural pressure of \SI{4.3}{\milli\bar}. 
Measurements were acquired at three axial locations and averaged in the reported data: one at the centre of the channel and two additional locations positioned \SI{0.5}{\milli\meter} upstream and downstream of the centre, respectively, to minimise end effects arising from clamping of the membrane at the channel ends. Following the approach of \citet{ducloue2017reopening}, each measured profile was fitted with a fourth-order polynomial. For deflated configurations in which the membrane came into contact with the bottom wall of the channel (hereafter referred to as the opposite wall contact regime), third-order polynomials were fitted to the contact regions, while fourth-order polynomials were used elsewhere. The fitting procedure was required because measurements were difficult to obtain in regions of large membrane slope. Consequently, for some pressures only part of the membrane profile could be measured directly (see Figure~\ref{fig: Tube Law Results}). The resulting fits were then used to determine the maximum membrane deflection and the area beneath the membrane profile via numerical integration using the trapezoidal rule. 

\subsection{Pressure-drop--flow-rate relationship measurements}\label{Pressure drop - flowrate relationship measurements}

\begin{figure}
  \centerline{\includegraphics[width=1\textwidth]{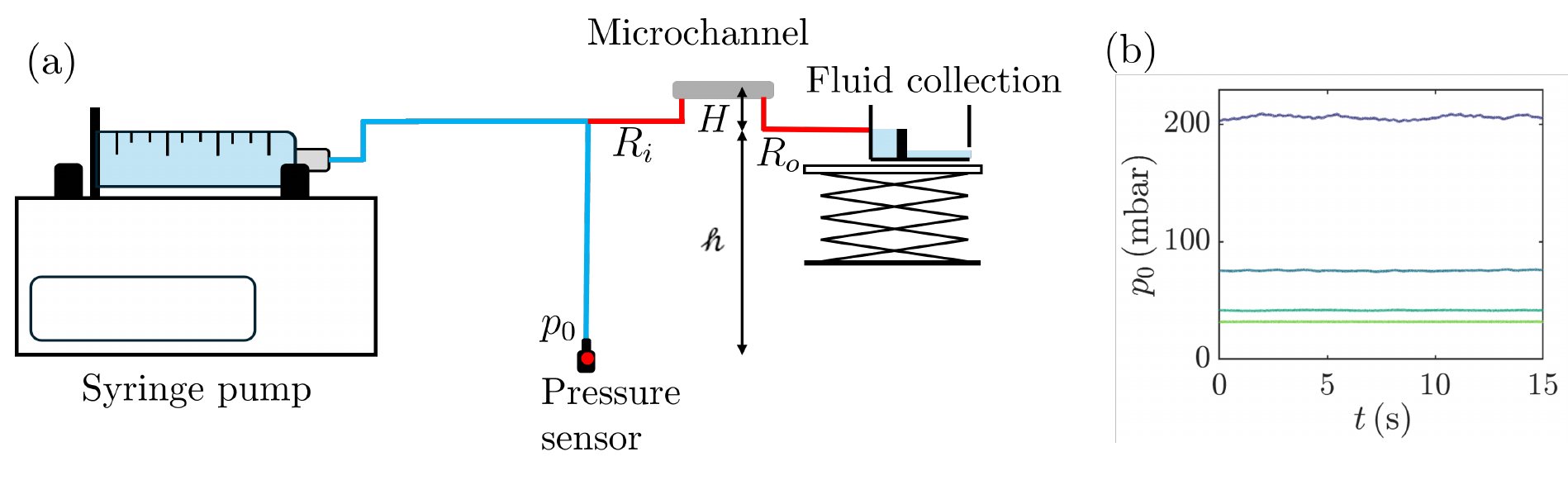}}% Images in 100% size
  \caption{(a) A diagram of the experimental setup used to measure the relationship between flow rate and pressure drop across the microchannel under different downstream hydraulic conditions. 
  (b) Representative time series of the pressure signal $p_0$ for injection flow rates of \SI{30}{\micro\liter\per\minute}, \SI{2}{\milli\liter\per\minute}, \SI{4}{\milli\liter\per\minute} and \SI{12}{\milli\liter\per\minute}, shown from bottom to top in order of increasing flow rate.} 
\label{fig: PQ Setup}
\end{figure}

The functionality of the device is measured by determining the relationship between the flow rate of the fluid through the channel and the pressure difference between the two ends of the channel. A schematic diagram of the corresponding experiment is shown in Figure~\ref{fig: PQ Setup}(a). The channel, placed flat to within 0.2\degree, was connected upstream through \SI{790}{\micro\meter} inner-diameter tubing to a \SI{100}{\milli\liter} airtight  syringe (SETonic) filled with perfluorinated fluid and operated using a  syringe pump (KD Legato 210), with a manufacturer-stated flow-rate accuracy of 0.35\%. A  pressure sensor (Honeywell 24PC Series), with $\pm$\SI{0.5}{\milli\bar} accuracy, was connected to the fluid supply line \SI{25}{\centi\meter} from the inlet to the channel. The sensor was interfaced with a DAC board (NI USB-6361) and a low-pass-filtered amplifier, allowing the upstream pressure to be recorded relative to atmospheric pressure. 
At the downstream end, the channel was connected through the same tubing of length \SI{15}{\centi\meter} to a collection reservoir with an overflow lip, which maintained a constant hydrostatic pressure as fluid flowed through the system. The reservoir was supported by an adjustable laboratory jack, enabling its vertical position to be varied and the outlet pressure to be controlled via the resulting hydrostatic head. Hence, the pressure was imposed at the outlet of the downstream tubing, and the pressure difference driving the flow inside the channel could be calculated using 
\begin{equation}
\label{Eq: DeltaPChip}
    \Delta p = p_0 - Q(R_i + R_o) - \rho g \mathscr{h},
\end{equation}
where $p_0$ is the pressure measured by the pressure sensor upstream and $Q$ is the volumetric flow rate. Here, $R_i$ is the hydraulic resistance of the portion of the inlet tubing between the channel and 
where the pressure sensor connects to the fluid supply line, and $R_o$ is the hydraulic resistance of the tubing downstream, $\mathscr{h}$ is the height of the reservoir relative to that of the pressure sensor and $g$ the acceleration due to gravity. The hydraulic resistances were measured experimentally by recording the pressure drop-flow rate relationship for the corresponding tubing segments and fitting a straight line to the resulting data to obtain the slopes \mbox{$R_i=$ \SI{9.02\pm0.3}{\micro\bar\min\micro\liter^{-1}}} and \mbox{$R_o=$ \SI{5.68\pm0.05}{\micro\bar\min\micro\liter^{-1}}}, respectively. This was independently verified by calculating the hydraulic resistance expected for rigid tubing of the same length and diameter.

Experiments were conducted at three values of the downstream hydrostatic pressure head, $\Pi =$ \SI{-11}{\milli\bar}, \SI{-8}{\milli\bar} and \SI{2}{\milli\bar}, determined using $\Pi = \rho g H$, where $H$ is the height difference between the channel and reservoir, and for a range of volumetric flow rates $Q$ between \SI{3}{\micro\liter\per\minute} and \SI{12}{\milli\liter\per\minute}. For each imposed flow rate, pressure recording commenced only after a two-minute settling period to allow the system to reach a steady state. The pressure was then recorded continuously for 15 seconds, yielding time series such as those shown in Figure~\ref{fig: PQ Setup}(b) for four representative values of the imposed flow rate. Four pressure measurements were acquired at each flow rate, with successive measurements separated by five minutes for flow rates below \SI{2}{\milli\liter\per\minute} and by two minutes for higher flow rates. The pressures reported below correspond to the mean of these four measurements, with the associated uncertainties given by their standard deviation. Averaging over multiple measurements helps to mitigate the effects of long-timescale oscillations generated by the syringe-pump stepper motor at low flow rates.

In these experiments, we also measured axial membrane profiles at selected flow rates once steady flow had been established. The measurements were obtained using the same confocal device and motorized translation stages described \S~\ref{Membrane Profile Measurements}. No fitting procedure was applied in this case, as the measured profiles were compared directly with the predictions of the theoretical model described below.

\section{Modelling}\label{Model}

A sketch of the problem setup is shown in Figure~\ref{fig: Chip Image}(b): a rectangular channel of length $L$, width $a$ and depth $h_0$ topped with an elastic incompressible membrane made from a neo-Hookean material. Fluid is injected at a constant volumetric flow rate $Q$, and collected downstream after exiting the outlet tubing, where atmospheric pressure is prescribed. A Cartesian coordinate system is chosen so that  the $x$ axis is in the cross channel direction, the $y$ axis is in the axial direction and the $z$   axis is along the depth of the channel, with $x$ = 0 corresponding  to the centre of the channel, the inlet of the channel located at  $y$ = 0 and $z$ = 0 corresponding to the bottom wall of the channel.

\subsection{Fluid Model}\label{Fluid Flow}
The Reynolds number, defined for our geometry as $\Rey = \rho U h_0^2 /\mu L$, where $\mu$
is the fluid dynamic viscosity and $U$ is the characteristic flow speed, is typically small within the microchannel (e.g. for $U$ on the order of \SI{0.1}{\meter\per\second},  $\Rey \sim$ 0.01). 
Hence the fluid flow can be modelled using the Stokes equations:
\begin{equation}
\nabla^2\mathbf{u} = \nabla p/\mu,\quad  \nabla\cdot\mathbf{u} = 0,
\label{Eqn: Stokes Main}
\end{equation}
subject to no slip boundary conditions on the walls of the channel:
\begin{equation}
\mathbf{u}(x= -a/2) = \mathbf{u}(x = a/2) = \mathbf{u}(z = 0) = \mathbf{u}(z = h(x,y)) = \mathbf{0}, \label{Eqn: No Slip}
\end{equation}
where $\mathbf{u}$ is the fluid velocity, $h(x,y)$ is the local depth of the channel following membrane deformation and $p$ is the fluid pressure. Since the channel is much longer and wider than it is deep, i.e.  $h_0\ll a \ll L $, we adopt the lubrication approximation. We therefore take $\mathbf{u} \approx u(x,y,z)\mathbf{\hat{y}}$, where $\mathbf{\hat{y}}$ is the unit vector in the $y$-direction, and assume that velocity gradients across the channel depth dominate, i.e.
\begin{equation}
    \frac{\partial u}{\partial z}\gg \frac{\partial u}{\partial y},\qquad \frac{\partial u}{\partial z}\gg \frac{\partial u}{\partial x}.
\end{equation}
Under these assumptions, the Stokes momentum equation (\ref{Eqn: Stokes Main}) reduces to $p\approx p(y)$ with
\begin{equation} \frac{\partial^2 u}{\partial z^2} = \frac{1}{\mu}\frac{\mathrm{d}p}{\mathrm{d}y}. \label{Eqn: Simplified Stokes} 
\end{equation}
Integrating (\ref{Eqn: Simplified Stokes}) and applying the no-slip boundary conditions (\ref{Eqn: No Slip}) at the upper and lower channel walls yields 
\begin{equation} u = -\frac{1}{2\mu}\frac{\mathrm{d}p}{\mathrm{d}y} z\bigl(h(x,y)-z\bigr). \label{Eqn: Stokes u} 
\end{equation} 
Note that this velocity does not satisfy the no-slip boundary conditions (\ref{Eqn: No Slip}) at the channel side walls, but for wide channels ($h_0 \ll a$) their effect is negligible (see, e.g., \citet{Christov2018}).

The volumetric flow rate $Q$ can be related to the pressure gradient within the fluid by integrating (\ref{Eqn: Stokes u}) across the channel cross-section perpendicular to the flow,
\begin{equation}
    Q = \int_{-a/2}^{a/2}\int_0^{h(x,y)}u\:\mathrm{d}z\mathrm{d}x = -\frac{B}{12\mu} \frac{\mathrm{d}p}{\mathrm{d}y}, \label{FlowIntegrated}
\end{equation}
where $B$ is given by 
\begin{equation}
    B = \int_{-a/2}^{a/2}h^3(x,y)\:\mathrm{d}x.
\end{equation}
The fluid pressure at the downstream end of the channel satisfies the boundary condition
\begin{equation}
    p(L) = R_oQ + \Pi,
    \label{Eqn: Lubrication BCs}
\end{equation}
where, as in (\ref{Eq: DeltaPChip}), $R_o$ is the hydraulic resistance of the outlet tubing and $\Pi$ is the imposed downstream hydrostatic pressure. 
Determining the flow within the compliant microfluidic channel therefore requires knowledge of its geometry, which is obtained from the membrane deformation model described next.

\subsection{Membrane Model}\label{Membrane Model}
\begin{figure}
  \centerline{\includegraphics[width=1\textwidth]{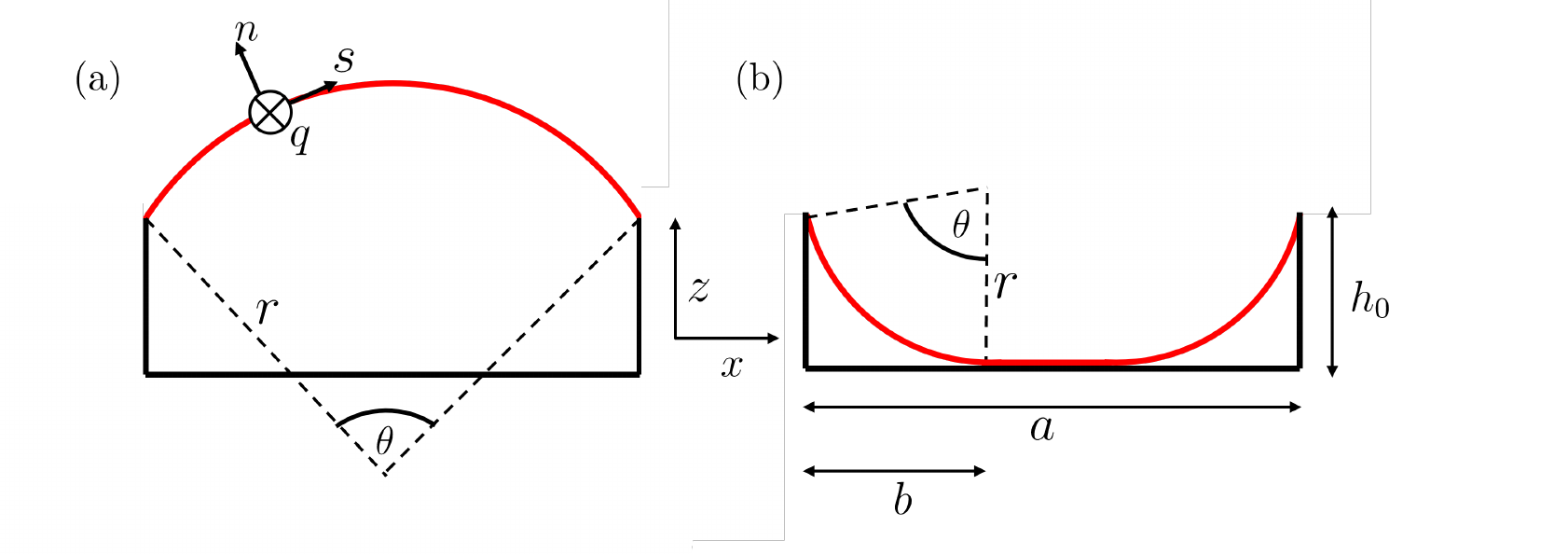}}
  \caption{Schematic of the channel cross-section perpendicular to the flow, showing the membrane (red) when it is (a) inflated and (b) deflated into contact with the bottom wall of the channel. 
  }
\label{fig: Membrane Model Diagram}
\end{figure}

When it is not in contact with the bottom channel wall, in the cross-channel direction the membrane is assumed to take the shape of a circular arc defined by a radius $r$ and opening angle $\theta$ (Figure \ref{fig: Membrane Model Diagram}(a)). When the membrane is sufficiently deflated to contact the bottom wall, the contact region is assumed to be straight and connected to the channel side walls by circular arcs of radius $r$, opening angle $\theta$ and projected cross-channel length $b=(r-h_0)\tan{\theta}$  (Figure \ref{fig: Membrane Model Diagram}(b)). The circular arcs have curvature $\kappa$, with $\lvert\kappa\rvert = 1/r$. If $w$ is the vertical deflection of the membrane from its flat configuration, then $h=h_0+w$ and hence
\begin{equation}
    \kappa  =   
    \left\{\begin{aligned}
    &  -\frac{2 h_0}{b^2 + h_0^2},\quad \text{if opposite wall contact has occurred},\\
    & \frac{8w(x=0)}{a^2 + 4w(x=0)^2},\quad \text{otherwise}.
    \end{aligned}
    \right.
    \label{kappaEq}
\end{equation}
Here $w(x=0)$ is the membrane deflection along the  channel centerline:   
\begin{equation}
    w(x=0) =   
    \left\{\begin{aligned}
    &  -h_0, \quad \text{if opposite wall contact has occurred},\\
    & a/2\tan{(\theta/4)},\quad \text{if $w(x=0)>0$},\\
    & -a/2\tan{(\theta/4)},\quad \text{otherwise}.
    \end{aligned}
    \right.\label{REq_w}
\end{equation}

Let us assume that $s$, $n$ and $q$ are the intrinsic membrane coordinates in the tangential, normal and axial directions as indicated in Figure~\ref{fig: Membrane Model Diagram}(a). Then, assuming that the membrane is neo-Hookean with shear modulus $G$, its strain energy function $W$ is given by
\begin{equation}
    W = \frac{G}{2}\left(\lambda_s^2 + \lambda_n^2 + \lambda_q^2 - 3 \right),
    \label{Eqn: NeoHookean Strain Energy}
\end{equation}
where $\lambda_s\,,\,\lambda_q\,,\,\lambda_n$ denote the principal stretches along $s\,,\,q,\,\,n$. In line with the experiments, the membrane is assumed to be incompressible, which implies $\lambda_s \lambda_n \lambda_q=1$, so that $\lambda_n^2=1/(\lambda_s \lambda_q)^2$ in (\ref{Eqn: NeoHookean Strain Energy}).  Thus, provided out-of-plane stresses in the membrane are negligible, the Cauchy stress in the cross-channel direction is given by \citep{Pearce2018-pk} 
\begin{equation}
    \sigma_{ss} = \lambda_s \frac{\partial W}{\partial \lambda_s}=G\left(\lambda_s^2 - \frac{1}{\lambda_s^2 \lambda_q^2}\right).
    \label{Eqn: Cauchy Stress}
\end{equation} 
The tension in the cross-channel direction, $T_s$, is then obtained by multiplying (\ref{Eqn: Cauchy Stress}) by the deformed thickness $\tilde{t} = t/(\lambda_s\lambda_q)$, where $t$ is the undeformed membrane thickness defined previously. This gives
\begin{equation}
    T_{s} = Gt\left(\frac{\lambda_s}{\lambda_q} - \frac{1}{\lambda_s^3 \lambda_q^3}\right).
    \label{Eqn: Cross-Channel Tension}
\end{equation} 
The manufacturing procedure implies that the membrane is stressed before it deflects, which induces the initial principal stretch $\lambda_0=a/\tilde{a}$, where $\tilde{a}$ is the width of the membrane in the stress-free configuration. Hence, the corresponding pre-tension $T_0$, assumed to be isotropic, is given by  
\begin{equation}
    T_0 = Gt\left(1 - \frac{1}{\lambda_0^6}\right).
\end{equation}
Using the assumption that the curved portion of the membrane forms a circular arc, the membrane stretch $\lambda_s$ is found to be
\begin{equation}
    \lambda_s  =   
    \left\{\begin{aligned}
    &  (a-2b+2\theta/\lvert\kappa\rvert)/\tilde{a},\quad \text{if  opposite wall contact has occurred},\\
    & \theta/(\tilde{a}\lvert\kappa\rvert),\quad \text{during deformations without opposite wall contact}.
    \end{aligned}
    \right.
    \label{LambdaEq}
\end{equation}
Since the channel is much longer than it is wide, the changes in $\lambda_q$ during the experiments can be assumed to be relatively small despite the membrane deflections, so $\lambda_q\approx \lambda_0$, and $T_s$ can be related to the transmural pressure $P$  via the Laplace law  
\begin{equation}
    P = {T_s}{\kappa}={Gt}\left(\frac{\lambda_s}{\lambda_0} - \frac{1}{\lambda_s^3 \lambda_0^3}\right)\kappa.
    \label{Eqn: Laplaces Law}
\end{equation}
Substituting (\ref{kappaEq}) and (\ref{LambdaEq}) into (\ref{Eqn: Laplaces Law}) results in \begin{equation}
    P = Gt\left(\frac{\lambda_s}{\lambda_0} - \frac{1}{\lambda_0^3\lambda_s^3} \right) \frac{2h_0}{b^2 + h_0^2},
    \label{Eqn: Opposite P Model}
\end{equation}
where 
\begin{equation}
    \lambda_s = \frac{(b^2+h_0^2)\theta}{\tilde{a}h_0} + \frac{a-2b}{\tilde{a}},
\end{equation}
if opposite wall contact has occurred. Otherwise, 
\begin{equation}
   P = Gt\left[\frac{\lambda_s}{\lambda_0} - \frac{1}{\lambda_s^3\lambda_0^3} \right] \frac{8w(x=0)}{a^2 + 4w(x=0)^2},
    \label{Eqn: Standard P Model}
\end{equation}
where
\begin{equation}
\lambda_s=\frac{\theta(a^2 + 4w(x=0)^2)}{8\tilde{a}\lvert w(x=0)\rvert}.
\end{equation}
 When the membrane deflections are small so that $\lambda_s \approx \lambda_0$, and $w(x=0) / \tilde{a} \ll 1$, (\ref{Eqn: Standard P Model}) can be linearised to yield 
\begin{equation}
    P \approx \frac{8T_0w(x=0)}{a^2},
    \label{Eqn: Standard P Model Simpl}
\end{equation}
which implies that the transmural pressure is proportional to the centreline deflection.

The formulated model, however, fails to acknowledge that the membrane is pinned to the channel boundaries near its inlet and outlet, suggesting the existence of boundary layers close to $y = 0, L$. We account for this by introducing tension in the axial force \mbox{balance \citep{Pedley1992}}
\begin{equation}
    p = P(A) - T_0\frac{\mathrm{d}^2(A/a)}{\mathrm{d}y^2},
    \label{Eqn: Axial Force Balance}
\end{equation}
where $A$ is the area of the channel cross-section in cross-channel direction, 
\begin{equation}
    A =   
    \left\{\begin{aligned}
    &  b(h_0+1/\lvert\kappa\rvert)-\theta/\kappa^2, \quad \text{if opposite wall contact has occurred},\\
    &  ah_0 - (\theta-\sin(\theta))/2\kappa\lvert\kappa\rvert,\quad \text{otherwise}, 
    \end{aligned}
    \right.
    \label{REq_A}
\end{equation}
and the pressure $P$ is expressed as a function of this area $P=P(A)$. Here, the tension in the axial direction is assumed to be constant and equal to the initial isotropic tension in line with the previous assumption about $\lambda_q$.  The balance (\ref{Eqn: Axial Force Balance}) implies that the difference in the fluid pressure, $p$, and the tube-law pressure, $P=P(A)$, is negligible outside tension boundary layers, $p\approx P$, but $P$ differs from $p$ where the membrane is pinned near the channel inlet/outlet. Hence, outside these boundary layers (e.g. the regions where measurements were taken in \S~\ref{Membrane Profile Measurements}), $P$ corresponds exactly to the transmural pressure. Equation (\ref{Eqn: Axial Force Balance}) is subjected to boundary conditions at both ends of the channel, where the cross sectional area is constant:
\begin{equation}
    A(y = 0) = A(y = L) = ah_0.
    \label{Eqn: Axial Force Balance BCs}
\end{equation}

Solving for the pressure-drop--flow-rate relationship in the soft microfluidic channel, therefore, involves combining the lubrication flow (\ref{FlowIntegrated}) with the axial stress balance (\ref{Eqn: Axial Force Balance}), where the tube-law pressure is determined using the relationship (\ref{Eqn: Standard P Model}), or, in the case of opposite wall contact, (\ref{Eqn: Opposite P Model}).  The boundary-value problem is solved by formulating the system of first order differential equations in terms of variables $\left\{A/a,\;{\mathrm{d}(A/a)}/{\mathrm{d}y},\;p\right\}$ using the fifth-order accuracy solver \texttt{bvp5c} in Matlab with a relative tolerance of $10^{-8}$. Continuation is used to ensure convergence, first using an initial guess corresponding to a flat membrane and $T_0 =$ \SI{100}{\kilo\pascal \,\meter^{-1}}, and using the solution to this as a new initial guess to iteratively decrease $T_0$ to the value determined by fitting. All solutions were confirmed to be mesh independent.  

\section{Results}\label{Results}

\subsection{Membrane Deflection}\label{MembraneResults}

\begin{figure}
  \centerline{\includegraphics[width=1\textwidth]{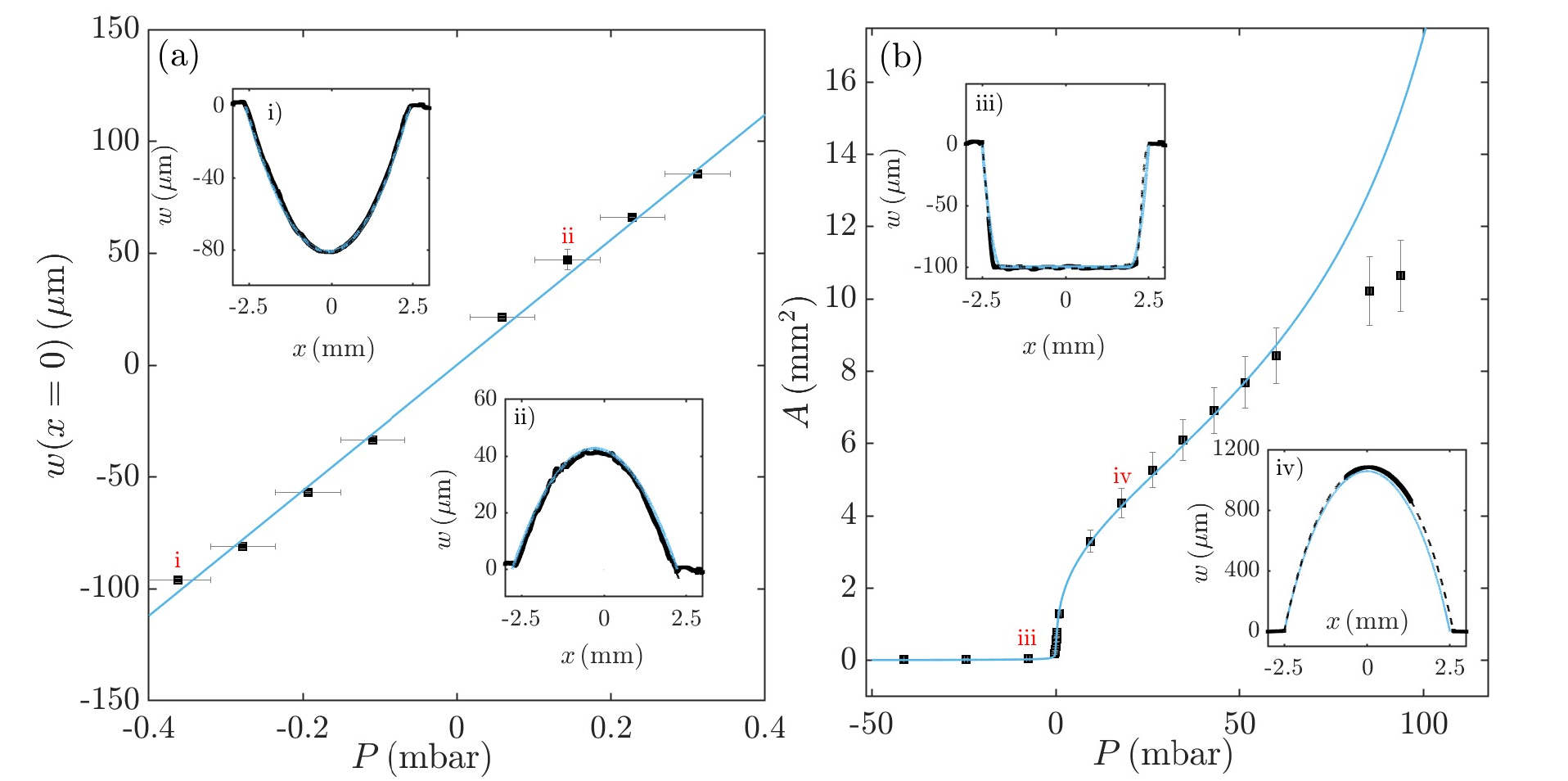}} 
  \caption{ (a) Relationship between the central membrane deflection and transmural pressure in the vicinity of zero pressure. (b) Transmural pressure as a function of the channel cross-sectional area across the channel, $A$.
 Experimental measurements (markers) are compared with predictions from the model in \S~\ref{Membrane Model} (blue lines) in both panels.
Insets i)–iv) show the membrane deformation profiles across the channel at the pressures indicated in the main panels: i) -0.36~mBar; ii) 0.14~mbar; iii) -7.5~mBar; iv) 17.7~mBar. Solid black, dashed black, and blue lines denote the experimental measurements, polynomial fits to the experimental measurements (see \S~\ref{Membrane Profile Measurements}), and model predictions, respectively.}
\label{fig: Tube Law Results}
\end{figure}

In the absence of flow, the blister tests described in \S\ref{Membrane Profile Measurements} relate the imposed transmural pressure to the resulting membrane deformation. Away from the inlet and outlet boundary layers, where $P=P(A)$ corresponds directly to the transmural pressure, this relationship is described by~(\ref{Eqn: Standard P Model}) or, in the opposite-wall-contact regime, by~(\ref{Eqn: Opposite P Model}). Here, we compare the model predictions with experimental measurements and use the resulting fits to determine the membrane pre-tension, $T_0$, and shear modulus, $G$. 

Instead of performing a two-parameter fit, we first fit for $T_0$ by focusing on the small-deflection regime, where the maximum deflection measured experimentally varies linearly with the imposed transmural pressure (Figure~\ref{fig: Tube Law Results}(a)). Using~(\ref{Eqn: Standard P Model Simpl}) we obtain $T_0 =$\SI{1.05(0.06)}{\pascal\meter^{-1}}. Figure~\ref{fig: Tube Law Results}(a) presents the results of the fitting procedure, showing excellent agreement between the experimental measurements of transmural pressure as a function of maximum membrane deflection and the model predictions obtained using the fitted value of $T_0$. The insets further show that the model accurately captures the representative membrane shapes observed experimentally within this regime.

Once the pre-tension is obtained using the small-deflection data, we use this value to fit the model to the experimental data over the whole range of pressures. Figure~\ref{fig: Tube Law Results}(b) plots the measured cross-channel area as a function of the imposed transmural pressure, and the line of the best fit to this data obtained for $G = $ \SI{0.51(0.02)}{\mega\pascal} using~(\ref{Eqn: Opposite P Model}) and (\ref{Eqn: Standard P Model}). Once again, excellent agreement is observed between the model predictions and the experimental measurements, both in the pressure-area relationship and in the representative membrane shapes shown in the insets, across the opposite-wall-contact regime and when the membrane is inflated. At larger transmural pressures ($P>60$~mbar), however, the agreement gradually worsens as the membrane undergoes substantial inflation, presumably because the constitutive assumption made in the model is no longer valid.  Similar trends have been reported by \citet{li2023swelling}, who also found that the tube law for PDMS membranes exhibit strain-stiffening behaviour at large deflections, due to a combination of geometric and constitutive non-linearities.

\subsection{Pressure-drop--Flow-rate Characteristics of the Compliant Channel}\label{Fluid Results}

\begin{figure}
  \centerline{\includegraphics[width=1.1\textwidth]{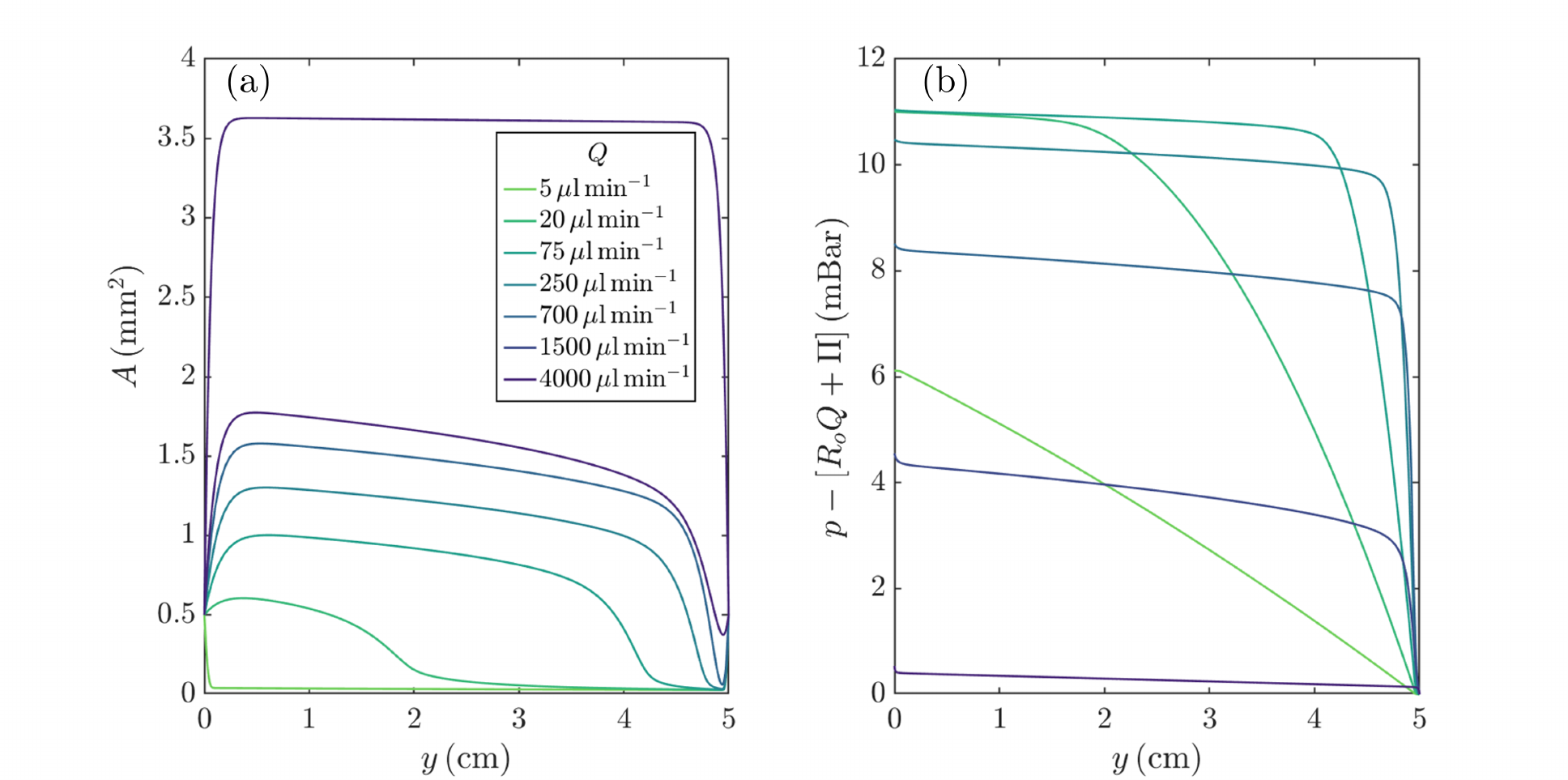}} % Images in 100% size
  \caption{Model predictions for $\Pi$ = \SI{-11}{\milli\bar}: (a) Variation of the cross-sectional area, $A$, along the channel for different flow rates, as indicated in the legend. (b) Corresponding fluid pressure relative to the pressure at the channel outlet, $p-p(L) = p-(R_oQ +\Pi)$, along the channel.}
\label{fig: Axial Profiles}
\end{figure}

Having obtained the membrane properties, we now explore the model further, concentrating on the flow through the channel at $\Pi = $ \SI{-11}{\milli\bar}. The axial profiles of the membrane area and pressure are shown in Figures~\ref{fig: Axial Profiles}(a) and \ref{fig: Axial Profiles}(b), respectively, for a range of injection flow rates $Q$ indicated by the legend. Note that the pressure is plotted relative to the pressure at the outlet of the channel. 

At the lowest flow rate, \SI{5}{\micro\liter\per\minute}, the membrane remains in opposite-wall contact throughout most of the channel, except within the tension boundary layers near its ends. As expected, the corresponding pressure distribution is therefore approximately linear in the axial direction. At $Q =$ \SI{20}{\micro\liter\per\minute}, the membrane lifts off the channel bottom near the inlet, though it remains deflated, whereas farther downstream the flow still passes through a section of the channel where opposite-wall contact is maintained. The corresponding pressure distribution is markedly nonlinear, with only weak variation in the region where the membrane has lifted off the bottom wall, followed by a steep pressure drop where opposite-wall contact persists. For even higher injection rates, e.g. $Q = \SI{75}{\micro\liter\per\minute}$, the membrane inflates upstream while maintaining the opposite wall contact near the outlet of the channel. As before, the pressure gradient is greatest in the region where opposite-wall contact persists. At still higher flow rates (\SI{250}{\micro\liter\per\minute} $\leq Q \leq$ \SI{1.5}{\milli\liter\per\minute}), the channel is inflated upstream and sufficiently opened downstream that there are no regions of opposite wall contact. Nevertheless, a local constriction remains near the downstream end of the channel, with the membrane recovering rapidly within the tension boundary layer. Once again, the majority of the pressure drop occurs within this region. 

In general, increasing the flow rate $Q$ causes both a larger fraction of the channel to become inflated and leads to greater levels of membrane inflation. By contrast, for $Q \geq$ \SI{75}{\micro\liter\per\minute} in Figure~\ref{fig: Axial Profiles}(b), the maximum pressure driving the flow decreases with increasing $Q$ as membrane inflation reduces the hydraulic resistance and localises the largest pressure gradients to the most constricted regions near the channel outlet.
Finally, for $Q = $ \SI{4}{\milli\liter\per\minute}, the membrane is substantially inflated throughout the channel and the cross-sectional area, $A$, remains nearly constant except within the tension boundary layers. This behaviour is consistent with Figure~\ref{fig: Tube Law Results}(a), which shows that the membrane becomes increasingly resistant to further inflation at large deformations, so that substantial increases in transmural pressure result in only modest changes in cross-sectional area. As a result, the pressure gradient for $Q = $ \SI{4}{\milli\liter\per\minute} in Figure~\ref{fig: Axial Profiles}(b) is relatively small and approximately uniform along the channel length.

\begin{figure}
  \centerline{\includegraphics[width=0.6\textwidth]{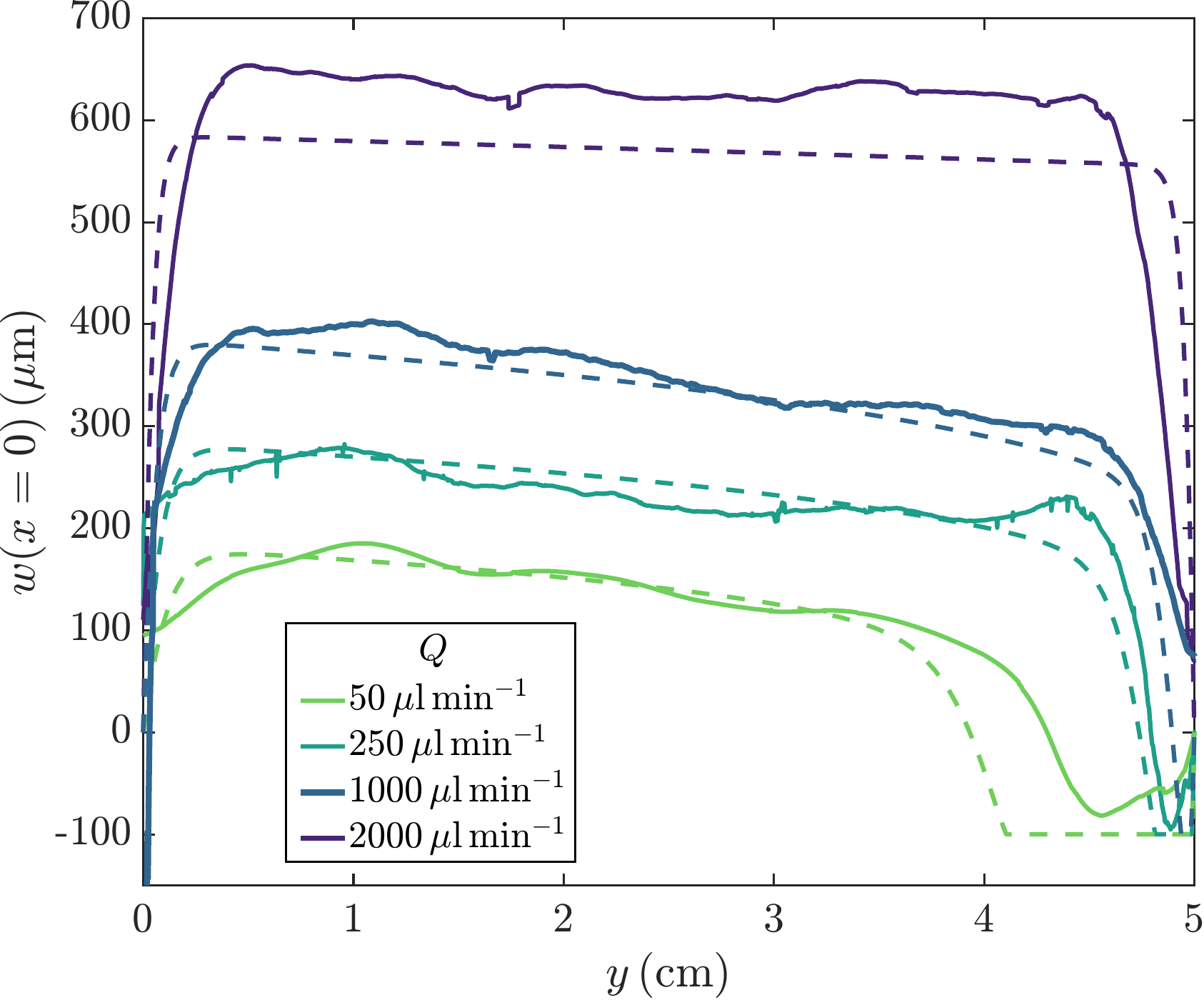}} % Images in 100% size
  \caption{Axial deflection profiles measured experimentally (solid lines) and predicted by the model (dashed lines) for four flow rates, as indicated in the legend, at $\Pi = $ \SI{-11}{\milli\bar}.  }
\label{fig: Axial Profiles Comparison}
\end{figure}

The predicted axial profiles were also compared with experimental measurements from a different microfluidic channel, as the channel used elsewhere in this study had unfortunately been damaged during the course of the experiments. This channel had the same geometry and was fabricated from the same material, but differences in the prestrain introduced during fabrication resulted in a slightly lower pretension, $T_0 = $ \SI{0.29}{\pascal\meter^{-1}}, determined using the fitting procedure described in \S~\ref{MembraneResults}. The axial deformation profiles are shown in Figure~\ref{fig: Axial Profiles Comparison}, where $w(x=0)$ is plotted along the channel for four different flow rates at $\Pi = $ \SI{-11}{\milli\bar}. The model predictions show good agreement with the experimental measurements, particularly at lower values of $Q$, where the deformation is smaller and the tube law is expected to be more accurate (see Figure~\ref{fig: Tube Law Results}). Elsewhere in the manuscript, the model is compared with experimental data obtained using the microfluidic channel with $T_0 =$\SI{1.05(0.06)}{\pascal\meter^{-1}} measured in Figure~\ref{fig: Tube Law Results}.

\begin{figure}
  \centerline{\includegraphics[width=0.6\textwidth]{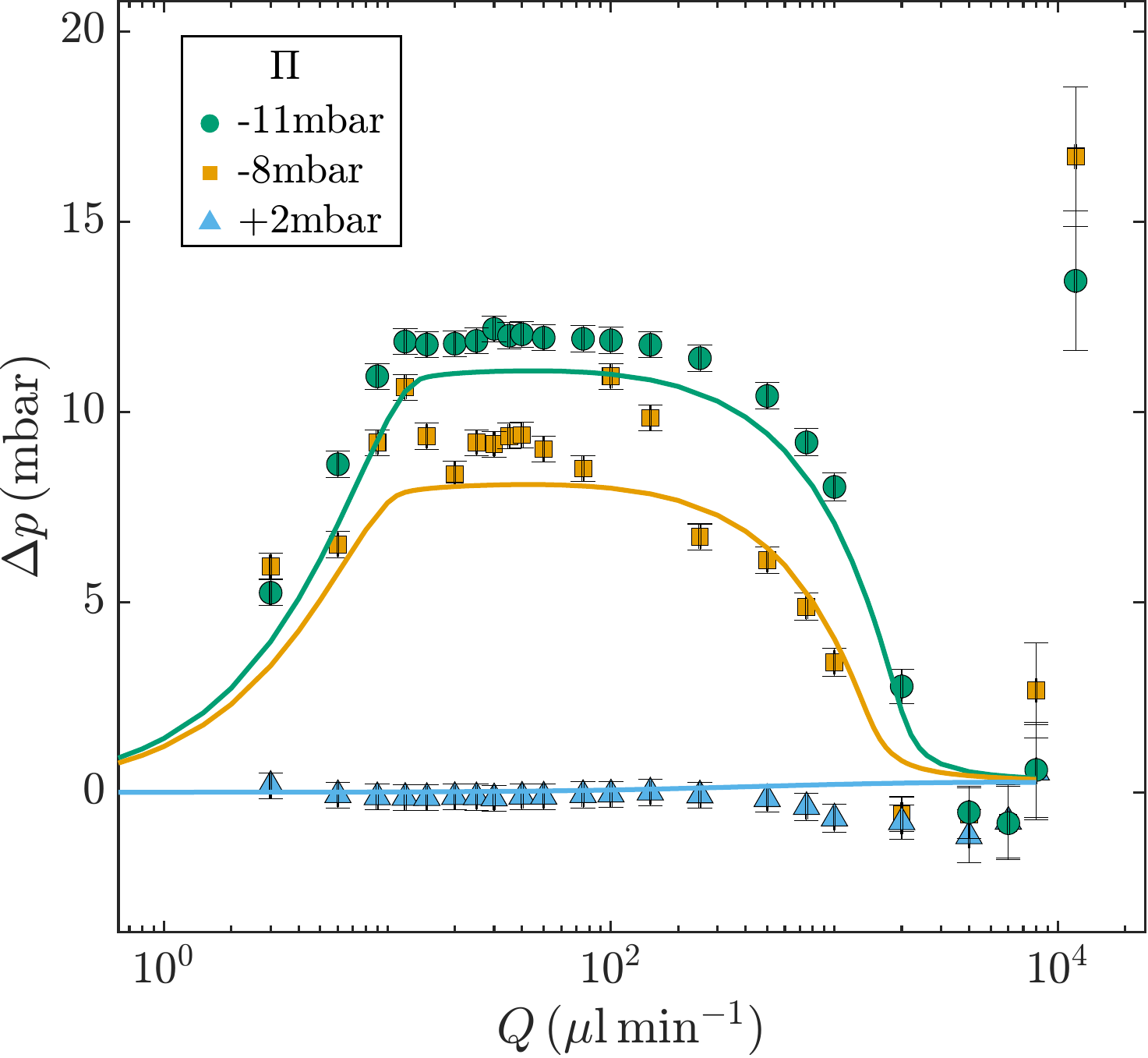}} 
  \caption{Pressure drop across the microfluidic channel $\Delta p$ as a function of flow rate $Q$ for three values of $\Pi$, as indicated in the legend. Markers denote experimental measurements and lines the predictions of the model presented in \S~\ref{Model}.
  }
\label{fig: PQ Results}
\end{figure}

The experimentally measured relationship between the pressure drop along the channel and the imposed flow rate is plotted in Figure~\ref{fig: PQ Results} for different values of the imposed hydrostatic pressure $\Pi$, that regulates the pressure at the downstream end of the elastic channel. (The flow-rate axis is shown on a logarithmic scale to make the low-flow-rate regime more readily visible.)  

When $\Pi = $ \SI{-11}{\milli\bar}, as in Figure~\ref{fig: Axial Profiles}, $\Delta p$ has a pronouncedly non-monotonic variation with $Q$. For sufficiently small $Q$, when most of the channel is in opposite wall contact, the resistance in the channel varies slowly with $Q$, and hence the pressure drop is approximately proportional to the imposed flow rate. However, for $Q \approx $ \SI{20}{\micro\liter\per\minute}, when a portion of the membrane is no longer touching the channel bottom in Figure~\ref{fig: Axial Profiles}(a), the resistance in the channel drops, leading to the pressure drop barely changing with the increasing flow rate and then dropping for intermediate values of $Q$ (\SI{150}{\micro\liter\per\minute} $\lesssim Q \leq $ \SI{7}{\milli\liter\per\minute}), for which large portions of the membrane are inflated. Note that the maximum pressure drop observed in this regime occurs primarily across the collapsed region near the downstream end of the channel (see the discussion of Figure~\ref{fig: Axial Profiles}(b) above) and is approximately equal to $-\Pi$, indicating that the pressure prescribed at the downstream end of the channel is dominated by the imposed hydrostatic head, which in turn determines the pressure drop.
Because the inflated regions of the channel contribute little to the overall pressure drop, $\Delta p$, increasing $Q$ further eventually results in less negative, and even positive, downstream pressures. Through the outlet boundary condition (\ref{Eqn: Lubrication BCs}), this corresponds to a reduction in the pressure drop across the channel relative to that observed at lower flow rates, when the imposed hydrostatic head $\Pi$ dominates the outlet pressure. 
When $\Pi \approx -R_o Q$, the pressure prescribed at the downstream end of the channel is close to zero, and the membrane can remain inflated throughout the channel. This suggests that only a small pressure drop is required to drive the flow through the compliant section. Indeed, for $Q \gtrsim $ \SI{3}{\milli\liter\per\minute} and $\Pi = $ \SI{-11}{\milli\bar} in Figure~\ref{fig: PQ Results}, the measured pressure drop appears to be close to zero and may even be slightly negative. This apparent behaviour is attributable to uncertainties in the determination of $R_o$, together with the fact that a substantial fraction of the measured pressure drop occurs across the rigid downstream components of the flow circuit, making the pressure drop associated with the compliant channel difficult to resolve accurately. The total pressure drop across the channel and outlet tubing, however, remains monotonic and strictly positive, as discussed in Appendix. %~\ref{appA}.

Overall, the non-monotonic dependence of the pressure drop on the imposed flow rate, observed for $\Pi = $ \SI{-11}{\milli\bar} and $Q \leq $ \SI{7}{\milli\liter\per\minute}, is captured remarkably well by the simple mathematical model developed in \S~\ref{Model}; see Figure~\ref{fig: PQ Results}, where the experimental measurements are shown alongside the theoretical predictions of pressure drop versus imposed flow rate. Notably, these  predictions are obtained without the introduction of any additional fitting parameters beyond the membrane properties, which were measured independently as described in \S~\ref{MembraneResults}. However, at still larger flow rates, the experimentally measured pressure drop begins to increase with $Q$ once again, in contrast to the predictions of the mathematical model. 
Several factors may contribute to this discrepancy. First, membrane deformation is expected to give rise to bending boundary layers of characteristic length $\sqrt{B/T_0}$, where $B = Et^3 / [12(1-\nu^2)]$ is the bending stiffness, $E = 2G(1+\nu)$ is the Young's modulus and $\nu$ the Poisson's ratio of the material ($\nu\approx0.5$ in case the of PDMS). These boundary layers may contribute up to \SI{1}{\milli\bar} to the overall pressure drop. This estimate was obtained by assuming the membrane to be flat within these boundary layers. Second, the finite channel width and the increase in channel depth associated with membrane deformation may also influence the pressure drop. Their combined contribution was estimated to be of the order of \SI{1}{\milli\bar} by solving the Stokes equations (\ref{Eqn: Stokes Main}) in an equivalent rigid channel geometry. However, neither effect is sufficiently large to account for the discrepancy between the measured and predicted pressure drops, which is of the order of \SI{10}{\milli\bar} in Figure~\ref{fig: PQ Results}. Instead, for $Q\gtrsim $ \SI{10}{\milli\liter\per\minute}, the estimated Reynolds number is no longer small, suggesting that inertial contributions neglected by the present lubrication model may become significant~\citep{Inamdar2020, Wang2021}. The resulting additional pressure losses are therefore the most likely explanation for the sharp increase in the experimentally measured pressure drop at high flow rates, and the disagreement between the theoretical predictions and experiments. 

A comparable non-monotonic dependence of pressure drop on flow rate was observed for $\Pi = $\SI{-8}{\milli\bar} in Figure~\ref{fig: PQ Results}, with a similarly high level of agreement between the experimental measurements and the model predictions.
For a positive hydrostatic pressure head ($\Pi = $ \SI{2}{\milli\bar} in Figure~\ref{fig: PQ Results}), however, the system exhibits qualitatively different behaviour, as the membrane remains inflated over the entire range of imposed flow rates. Consequently, the pressure drop across the channel remains very small throughout most of the investigated flow-rate range, namely for $Q <$ \SI{6}{\milli\liter\per\minute}. Nevertheless, for all values of $\Pi$, the pressure drop increases sharply once the flow rate becomes sufficiently large. Beyond this point, the outlet pressure, the sole parameter distinguishing the sets of data in Figure~\ref{fig: PQ Results}, is dominated by the viscous pressure drop across the outlet tubing $R_oQ$. As a result, all the data collapses onto a single master curve.

\section{Conclusions}
\label{Conclusions}

In this paper, we investigate elastohydrodynamic interactions in a long, shallow microchannel with an initially rectangular cross-section and a thin membrane forming its upper wall. The membrane undergoes a broad range of deformations, from opposite-wall contact to deflections much larger than the undeformed channel depth. The viscous resistance of the downstream tubing imposes a flow-rate-dependent outlet pressure, while the reservoir height is varied independently to offset the transmural pressure across the membrane and hence control the degree of inflation or collapse at zero flow.

We characterise the resulting behaviour through the pressure-drop--flow-rate relationship. Experiments performed at different hydrostatic heads, $\Pi$, show that, for $\Pi<0$, the pressure drop decreases with increasing flow rate over an intermediate range, giving rise to negative differential resistance. For positive $\Pi$, however, the pressure-drop--flow-rate relationship remains monotonic.

We develop a reduced-order model of the flow in the microchannel by treating the membrane as neo-Hookean and tension-dominated, and coupling the corresponding wall equations to the lubrication equations governing the flow. The model accurately captures the measured cross-sectional area over the range of transmural pressures considered in the study, although it predicts somewhat greater membrane inflation for pressures larger than \SI{60}{\milli\bar}. The membrane prestress and shear modulus are determined by fitting the hydrostatic tube law measurements.
With no further fitting parameters, the model accurately reproduces the initial increase and subsequent decrease in the pressure-drop--flow-rate relationship observed experimentally for negative $\Pi$, up to $Q\approx$\SI{7}{\milli\liter\per\minute}. At higher flow rates (e.g. $Q=$\SI{10}{\milli\liter\per\minute}), however, the measured pressure drop rises sharply above the model prediction, suggesting that inertial effects, neglected in the model, become important. 

The axial profiles obtained when $\Pi<0$ reveal the mechanism underlying the negative differential resistance. As the upstream portion of the membrane begins to inflate while the outlet pressure remains negative, the pressure drop becomes concentrated within the constricted downstream region of the microchannel. Increasing the flow rate raises the outlet pressure, $R_oQ+\Pi$, causing this region to reopen. The large difference in hydraulic resistance between the collapsed and inflated states allows the channel resistance to decrease sufficiently rapidly with $Q$ to outweigh the increase in flow rate, resulting in negative differential resistance as the downstream constriction recedes. By contrast, for positive $\Pi$, the channel is already inflated throughout at zero flow, so no comparable reopening occurs and the $\Delta p - Q$ relationship remains monotonic. While similar non-monotonic pressure-drop--flow-rate relationships are known from experimental studies of high-Reynolds-number flows in collapsible tubes \citep{Conrad1969}, we show here how such behaviour is accurately captured by a low-order model of a microfluidic channel flow that accounts for axial and transverse pre-stress in the deformable membrane bounding the channel.

Our results also highlight opportunities for exploiting the nonlinear response of compliant channels in the design of tunable microfluidic devices. For example, membrane prestress could serve as an additional design parameter for tuning the hydraulic response, while also enabling access to mechanical regimes with multiple stable configurations. The quantitative framework developed here provides a basis for exploring such regimes and their interaction with the surrounding hydraulic circuit. This could give rise to considerably richer flow responses: viscous flow has been shown to trigger snap-through of bistable flexible walls and shells, producing abrupt geometric reconfigurations and corresponding sharp changes in hydraulic resistance that can be exploited for passive flow control~\citep{Gomez2017, Ledda2025}. At the network level, nonlinear soft elements exhibiting negative differential resistance can generate hysteretic pressure–flow responses and history-dependent hydraulic resistance, allowing the same imposed conditions to support different flow states depending on the loading history~\citep{MartinezCalvo2024}. The soft microfluidic channels considered here could therefore provide a practical platform for realising similar functionality, owing to their simple geometry and relative ease of fabrication.
\\

The authors report no conflict of interest.
\\

The data supporting this study are available at\\   
\url{https://github.com/AdamManeely02/Tensile-Prestress-Microchannel}.

%\begin{acknowledgments}
The authors are grateful to Dhruv Mistry, Lewis Melvin, Martin Quinn, William Anderson. A.M. would like to acknowledge the financial support from the University of Manchester. F.B. would like to acknowledge the Royal
Society (URF/R1/211730). D.P.P. would like to acknowledge support from the  Leverhulme Trust (RPG-2025-128).
%\end{acknowledgments}

% \begin{appen}

\section{Appendix}\label{appA}
\begin{figure}
  \centerline{\includegraphics[width=0.6\textwidth]{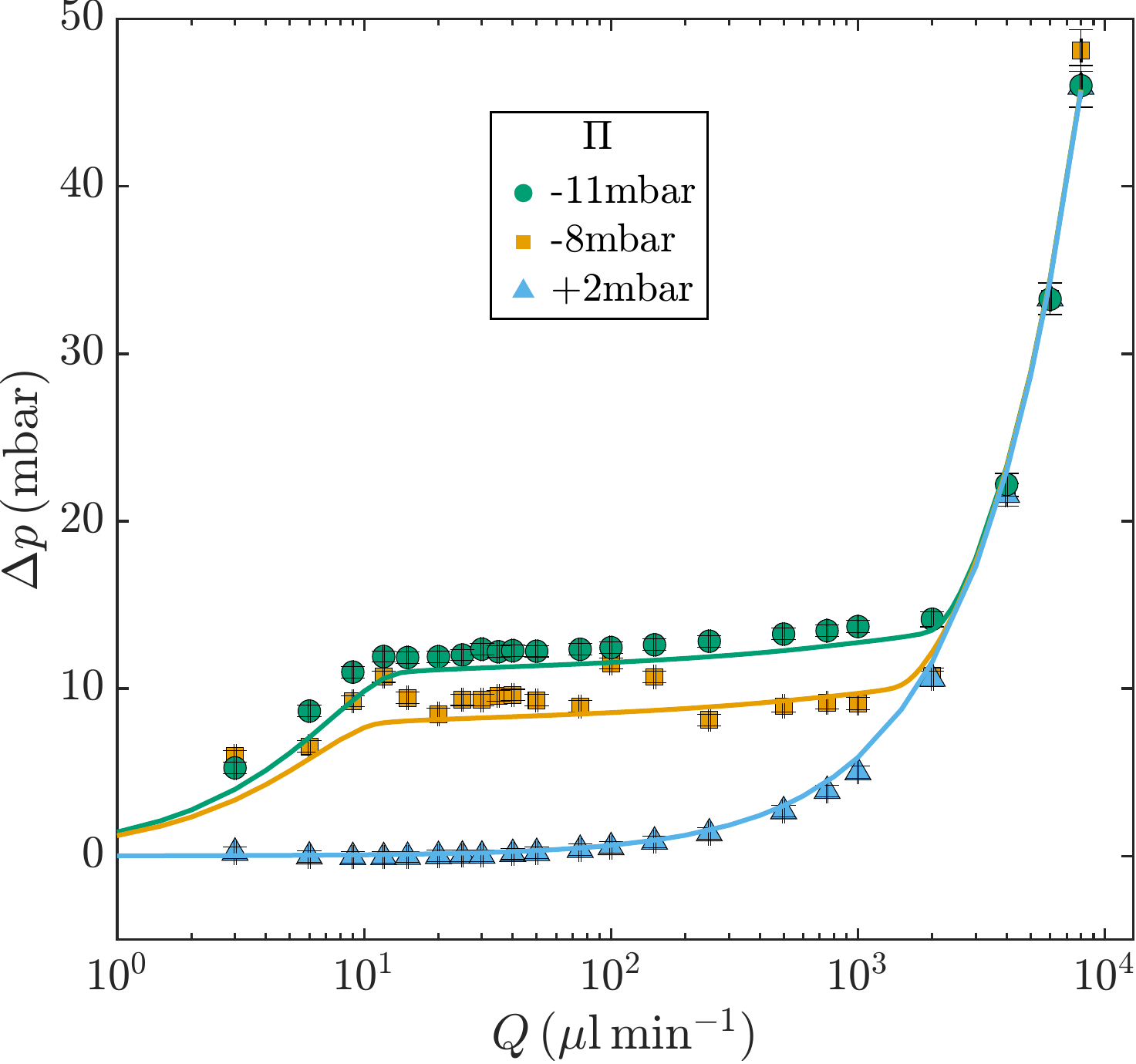}} % Images in 100% size
  \caption{Pressure drop across the microfluidic channel and outlet tubing $\Delta p + R_oQ$ as a function of flow rate $Q$ for three values of $\Pi$, as indicated in the legend. Markers denote experimental measurements and lines the predictions of the model presented in \S~\ref{Model}.}
\label{fig: PQ Results Outlet}
\end{figure}

Figure \ref{fig: PQ Results Outlet} shows the relationship between pressure drop across the microfluidic channel and outlet tubing given by $\Delta p + R_oQ$, and flow rate. The relationship between driving pressure and flow rate across the entire system is nonlinear but monotonic. At low flow rates ($Q \lesssim$ \SI{100}{\micro\liter\per\minute}), $R_oQ$ is negligible compared to the pressure drop across the microfluidic channel, and the results are therefore similar to those presented in Figure~\ref{fig: PQ Results}. At higher flow rates, the pressure drop along the outlet tubing becomes increasingly significant, such that the decrease in $\Delta p$ is outweighed by the increasing contribution from $R_oQ$. For $\Pi < 0$, this produces a flatter portion of the curve over \SI{100}{\micro\liter\per\minute} $ \lesssim Q \lesssim$ \SI{1}{\milli\liter\per\minute} rather than the decrease seen in Figure~\ref{fig: PQ Results}, followed by a steep increase in pressure drop once $R_oQ$ becomes dominant. Hence, the flatter portion of the $\Pi < 0$ curves corresponds to the regime in which the downstream constriction is progressively reopening.

% \end{appen}

\FloatBarrier
\bibliographystyle{jfm}
\bibliography{jfm}

@article{Inamdar2020,
  author  = {Inamdar, T. C. and Wang, X. and Christov, I. C.},
  title   = {Unsteady fluid--structure interactions in a soft-walled microchannel: A one-dimensional lubrication model for finite Reynolds number},
  journal = {Phys. Rev. Fluids},
  volume  = {5},
  number  = {6},
  pages   = {064101},
  year    = {2020},
  doi     = {10.1103/PhysRevFluids.5.064101}
}

@article{MartinezCalvo2024,
  author  = {Mart{\'i}nez-Calvo, A. and Biviano, M. D. and Christensen, A. H. and Katifori, E. and Jensen, K. H. and Ruiz-Garc{\'i}a, M.},
  title   = {The Fluidic Memristor as a Collective Phenomenon in Elastohydrodynamic Networks},
  journal = {Nature Comm.},
  volume  = {15},
  number  = {1},
  pages   = {3121},
  year    = {2024},
  doi     = {10.1038/s41467-024-47110-0}
}

@article{Ledda2025,
  author  = {Ledda, P. G. and Garg, H. and {\O}stergaard{-C}lausen, V. and {Krumenacker Rudzki}, L. and Madary, A. and Pezzulla, M.},
  title   = {Fluid-Induced Snap-Through Instability of Spherical Shells},
  journal = {Phys. Rev. Lett.},
  volume  = {135},
  pages   = {234002},
  year    = {2025},
  doi     = {10.1103/ltqy-d53p}
}

@article{10.1115/1.3426281,
    author = {Shapiro, A. H.},
    title = {Steady flow in collapsible tubes},
    journal = {J. Biomech. Eng.},
    volume = {99},
    number = {3},
    pages = {126-147},
    year = {1977},
    doi = {10.1115/1.3426281}
}

@article{https://doi.org/10.1113/jphysiol.1912.sp001511,
author = {Knowlton, F. P. and Starling, E. H.},
title = {The influence of variations in temperature and blood-pressure on the performance of the isolated mammalian heart},
journal = {J. Physiol.},
volume = {44},
number = {3},
pages = {206-219},
doi = {https://doi.org/10.1113/jphysiol.1912.sp001511},
year = {1912}
}

@article{10.1098/rspa.2014.0015,
    author = {Pihler-Puzović, D. and Pedley, T. J.},
    title = {Flutter in a quasi-one-dimensional model of a collapsible channel},
    journal = {Proc. Roy. Soc. A},
    volume = {470},
    number = {2166},
    pages = {20140015},
    year = {2014},
    month = {06},
    doi = {10.1098/rspa.2014.0015}
}

@article{Vlassak_Nix_1992, 
title={A new bulge test technique for the determination of Young’s modulus and Poisson’s ratio of thin films}, 
volume={7}, 
DOI={10.1557/JMR.1992.3242}, 
number={12}, 
journal={J. Materials Res.}, 
author={Vlassak, J.J. and Nix, W.D.}, 
year={1992}, 
pages={3242–3249}
}

@article{Ball_Balmforth_Delfel_MacKenzie_Martinez_2026, 
title={Elastically encapsulated core annular flow}, 
volume={1027}, 
DOI={10.1017/jfm.2025.11002}, 
journal={J. Fluid Mech.}, 
author={Ball, T. V. and Balmforth, N. J. and Delfel, S. and MacKenzie, J. and Martinez, D. M.}, 
year={2026}, 
pages={A30}
}

@article{https://doi.org/10.1002/admt.202401468,
author = {Takahashi, R. and Tanaka, A. and Saito, T. and Ohashi, S. and Muto, M. and Yamaguchi, M.},
title = {Organ-on-a-chip platforms created through buckled microchannels of porous hydrogel films},
journal = {Adv. Mater. Technol.},
volume = {10},
number = {7},
pages = {2401468},
doi = {https://doi.org/10.1002/admt.202401468},
year = {2025}
}

@article{hcfn-z67n,
  title = {Experimental investigation of the flow rate--pressure drop relation of a viscoelastic Boger fluid in a deformable channel},
  author = {Chun, S. and Christov, I. C. and Feng, J.},
  journal = {Phys. Rev. Applied},
  volume = {24},
  issue = {3},
  pages = {034001},
  numpages = {8},
  year = {2025},
  month = {Sep},
  publisher = {American Physical Society},
  doi = {10.1103/hcfn-z67n},
  url = {https://link.aps.org/doi/10.1103/hcfn-z67n}
}

@article{Christov2021,
  author    = {Christov, I. C.},
  title     = {Soft hydraulics: From newtonian to complex fluid flows through compliant conduits},
  journal   = {J. Physics: Cond. Matter},
  year      = {2021},
  month     = nov,
  volume    = {34},
  number    = {6},
  pages     = {063001},
  publisher = {IOP Publishing},
  issn      = {1361-648X},
  doi       = {10.1088/1361-648x/ac327d},
  url       = {https://doi.org/10.1088/1361-648X/ac327d}
}

@article{Heil2011,
  author    = {Heil, M. and Hazel, A. L.},
  title     = {Fluid-structure interaction in internal physiological flows},
  journal   = {Ann. Rev. Fluid Mech.},
  year      = {2011},
  month     = jan,
  volume    = {43},
  number    = {1},
  pages     = {141--162},
  publisher = {Annual Reviews},
  issn      = {1545-4479},
  doi       = {10.1146/annurev-fluid-122109-160703},
  url       = {https://doi.org/10.1146/annurev-fluid-122109-160703}
}

@article{Grotberg2004,
  author    = {Grotberg, J. B. and Jensen, O. E.},
  title     = {Biofluidic mechanics in flexible tubes},
  journal   = {Ann. Rev. Fluid Mech.},
  year      = {2004},
  month     = jan,
  volume    = {36},
  number    = {1},
  pages     = {121--147},
  publisher = {Annual Reviews},
  issn      = {1545-4479},
  doi       = {10.1146/annurev.fluid.36.050802.121918},
  url       = {https://doi.org/10.1146/annurev.fluid.36.050802.121918}
}

@article{Stone2004,
  author    = {Stone, H.A. and Stroock, A.D. and Ajdari, A.},
  title     = {Engineering flows in small devices: microfluidics toward a lab-on-a-chip},
  journal   = {Ann. Rev. Fluid Mech.},
  year      = {2004},
  month     = jan,
  volume    = {36},
  number    = {1},
  pages     = {381--411},
  publisher = {Annual Reviews},
  issn      = {1545-4479},
  doi       = {10.1146/annurev.fluid.36.050802.122124},
  url       = {https://doi.org/10.1146/annurev.fluid.36.050802.122124}
}

@article{Gervais2006,
  author    = {Gervais, T. and El-Ali, J. and Günther, A. and Jensen, K. F.},
  title     = {Flow-induced deformation of shallow microfluidic channels},
  journal   = {Lab on a Chip},
  year      = {2006},
  volume    = {6},
  number    = {4},
  pages     = {500},
  publisher = {Royal Society of Chemistry (RSC)},
  issn      = {1473-0189},
  doi       = {10.1039/b513524a},
  url       = {https://doi.org/10.1039/B513524A}
}

@article{Hardy2009,
  author    = {Hardy, B. S. and Uechi, K. and Zhen, J. and Pirouz, K. H.},
  title     = {The deformation of flexible {PDMS} microchannels under a pressure driven flow},
  journal   = {Lab Chip},
  year      = {2009},
  volume    = {9},
  number    = {7},
  pages     = {935--938},
  publisher = {Royal Society of Chemistry (RSC)},
  issn      = {1473-0189},
  doi       = {10.1039/b813061b},
  url       = {https://doi.org/10.1039/B813061B}
}

@article{Christov2018,
  author    = {Christov, I. C. and Cognet, V. and Shidhore, T. C. and Stone, H. A.},
  title     = {Flow rate–pressure drop relation for deformable shallow microfluidic channels},
  journal   = {J. Fluid Mech.},
  year      = {2018},
  month     = feb,
  volume    = {841},
  pages     = {267--286},
  publisher = {Cambridge University Press (CUP)},
  issn      = {1469-7645},
  doi       = {10.1017/jfm.2018.30},
  url       = {https://doi.org/10.1017/jfm.2018.30}
}

@article{Xia2017,
  author    = {Xia, H. M. and Wu, J. W. and Wang, Z. P.},
  title     = {The negative-differential-resistance ({NDR}) mechanism of a hydroelastic microfluidic oscillator},
  journal   = {J. Micromech. Microeng.},
  year      = {2017},
  month     = may,
  volume    = {27},
  number    = {7},
  pages     = {075001},
  publisher = {IOP Publishing},
  issn      = {1361-6439},
  doi       = {10.1088/1361-6439/aa703b},
  url       = {https://doi.org/10.1088/1361-6439/aa703b}
}

@article{Melvin2025,
  author    = {Melvin, L. and Peng, G. G. and Pihler-Puzović, D. and Box, F.},
  title     = {Choking the flow in soft {H}ele-{S}haw cells: the role of elastomer geometry},
  journal   = {J. Fluid Mech.},
  year      = {2025},
  month     = aug,
  volume    = {1016},
  publisher = {Cambridge University Press (CUP)},
  issn      = {1469-7645},
  doi       = {10.1017/jfm.2025.10425},
  url       = {https://doi.org/10.1017/jfm.2025.10425}
}

@article{Gomez2017,
  author    = {Gomez, M. and Moulton, D. E. and Vella, D.},
  title     = {Passive control of viscous flow via elastic snap-through},
  journal   = {Phys. Rev. Lett.},
  year      = {2017},
  month     = oct,
  volume    = {119},
  number    = {14},
  publisher = {American Physical Society (APS)},
  issn      = {1079-7114},
  doi       = {10.1103/physrevlett.119.144502},
  url       = {https://doi.org/10.1103/PhysRevLett.119.144502}
}

@article{Raj2016,
  author    = {Raj, A. and Sen, A. K.},
  title     = {Flow-induced deformation of compliant microchannels and its effect on pressure–flow characteristics},
  journal   = {Microfluidics and Nanofluidics},
  year      = {2016},
  month     = jan,
  volume    = {20},
  number    = {2},
  publisher = {Springer Science and Business Media LLC},
  issn      = {1613-4990},
  doi       = {10.1007/s10404-016-1702-9},
  url       = {https://doi.org/10.1007/s10404-016-1702-9}
}

@article{Bennet2021,
  author    = {Bennet, T. J. and Randhawa, A. and Hua, J. and Cheung, K. C.},
  title     = {Airway-on-a-chip: designs and applications for lung repair and disease},
  journal   = {Cells},
  year      = {2021},
  month     = jun,
  volume    = {10},
  number    = {7},
  pages     = {1602},
  publisher = {MDPI AG},
  issn      = {2073-4409},
  doi       = {10.3390/cells10071602},
  url       = {https://doi.org/10.3390/cells10071602}
}

@article{Cheung2012,
  author    = {Cheung, P. and Toda-Peters, K. and Shen, A. Q.},
  title     = {In situ pressure measurement within deformable rectangular polydimethylsiloxane microfluidic devices},
  journal   = {Biomicrofluidics},
  year      = {2012},
  month     = may,
  volume    = {6},
  number    = {2},
  publisher = {AIP Publishing},
  issn      = {1932-1058},
  doi       = {10.1063/1.4720394},
  url       = {https://doi.org/10.1063/1.4720394}
}

@article{Wang2019,
  author    = {Wang, X. and Christov, I. C.},
  title     = {Theory of the flow-induced deformation of shallow compliant microchannels with thick walls},
  journal   = {Proc. Roy. Soc. A},
  year      = {2019},
  month     = nov,
  volume    = {475},
  number    = {2231},
  pages     = {20190513},
  publisher = {The Royal Society},
  issn      = {1471-2946},
  doi       = {10.1098/rspa.2019.0513},
  url       = {https://doi.org/10.1098/rspa.2019.0513}
}

@article{Wellman2014,
  author    = {Wellman, A. and Genta, P. R. and Owens, R. L. and Edwards, B. A. and Sands, S. A. and Loring, S. H. and White, D. P. and Jackson, A. C. and Pedersen, O. F. and Butler, J. P.},
  title     = {Test of the {S}tarling resistor model in the human upper airway during sleep},
  journal   = {J. Appl. Physiol.},
  year      = {2014},
  month     = dec,
  volume    = {117},
  number    = {12},
  pages     = {1478--1485},
  publisher = {American Physiological Society},
  issn      = {1522-1601},
  doi       = {10.1152/japplphysiol.00259.2014},
  url       = {https://doi.org/10.1152/japplphysiol.00259.2014}
}

@article{Pinsky2024,
  author    = {Pinsky, M. R. and García, M. I. M. and Dubin, A.},
  title     = {Significance of critical closing pressures ({S}tarling resistors) in arterial circulation},
  journal   = {Critical Care},
  year      = {2024},
  month     = apr,
  volume    = {28},
  number    = {1},
  publisher = {Springer Science and Business Media LLC},
  issn      = {1364-8535},
  doi       = {10.1186/s13054-024-04912-4},
  url       = {https://doi.org/10.1186/s13054-024-04912-4}
}

@article{Conrad1969,
  author    = {Conrad, W. A.},
  title     = {Pressure-flow relationships in collapsible tubes},
  journal   = {IEEE Trans. Biomed. Eng.},
  year      = {1969},
  month     = oct,
  volume    = {BME-16},
  number    = {4},
  pages     = {284--295},
  publisher = {Institute of Electrical and Electronics Engineers (IEEE)},
  issn      = {0018-9294},
  doi       = {10.1109/tbme.1969.4502660},
  url       = {https://doi.org/10.1109/tbme.1969.4502660}
}

@article{Pane2008,
  author    = {Pane, I. Z. and Asano, T.},
  title     = {Investigation on bistability and fabrication of bistable prestressed curved beam},
  journal   = {Jap. J. Appl. Phys.},
  year      = {2008},
  month     = jun,
  volume    = {47},
  number    = {6S},
  pages     = {5291},
  publisher = {IOP Publishing},
  issn      = {1347-4065},
  doi       = {10.1143/jjap.47.5291},
  url       = {https://doi.org/10.1143/JJAP.47.5291}
}

@article{Anand2020,
  author    = {Anand, V. and Muchandimath, S. C. and Christov, I. C.},
  title     = {Hydrodynamic bulge testing: materials characterization without measuring deformation},
  journal   = {J. Appl. Mech.},
  year      = {2020},
  month     = mar,
  volume    = {87},
  number    = {5},
  publisher = {ASME International},
  issn      = {1528-9036},
  doi       = {10.1115/1.4046297},
  url       = {https://doi.org/10.1115/1.4046297}
}

@BOOK{Bruus2007-rc,
  title     = {Theoretical microfluidics},
  author    = {Bruus, H.},
  publisher = {Oxford University Press},
  series    = {Oxford Master Series in Physics},
  month     =  {nov},
  year      =  {2007},
  address   = {London, England},
  number = {18}
}

@article{Wang2021,
  author    = {Wang, X. and Christov, I. C.},
  title     = {Reduced models of unidirectional flows in compliant rectangular ducts at finite Reynolds number},
  journal   = {Phys. Fluids},
  year      = {2021},
  month     = oct,
  volume    = {33},
  number    = {10},
  publisher = {AIP Publishing},
  issn      = {1089-7666},
  doi       = {10.1063/5.0062252},
  url       = {https://doi.org/10.1063/5.0062252}
}

@article{BERTRAM2000,
  author    = {Bertram, C.D.},
  title     = {Simple resistive models for steady flow through uniform and tapered-stiffness collapsible tubes},
  journal   = {J. Fluids Struct.},
  year      = {2000},
  month     = jul,
  volume    = {14},
  number    = {5},
  pages     = {593--612},
  publisher = {Elsevier BV},
  issn      = {0889-9746},
  doi       = {10.1006/jfls.2000.0292},
  url       = {https://doi.org/10.1006/jfls.2000.0292}
}

@article{Chakraborty2012,
  author    = {Chakraborty, D. and Prakash, J. R. and Friend, J. and Yeo, L.},
  title     = {Fluid-structure interaction in deformable microchannels},
  journal   = {Phys. Fluids},
  year      = {2012},
  month     = oct,
  volume    = {24},
  number    = {10},
  publisher = {AIP Publishing},
  issn      = {1089-7666},
  doi       = {10.1063/1.4759493},
  url       = {https://doi.org/10.1063/1.4759493}
}

@article{Pedley1992,
  author    = {Pedley, T. J.},
  title     = {Longitudinal tension variation in collapsible channels: A new mechanism for the breakdown of steady flow},
  journal   = {J. Biomech. Eng.},
  year      = {1992},
  month     = feb,
  volume    = {114},
  number    = {1},
  pages     = {60--67},
  publisher = {ASME International},
  issn      = {1528-8951},
  doi       = {10.1115/1.2895451},
  url       = {https://doi.org/10.1115/1.2895451}
}

@article{Guyard2022,
  author    = {Guyard, G. and Restagno, F. and McGraw, J. D.},
  title     = {Elastohydrodynamic relaxation of soft and deformable microchannels},
  journal   = {Phys. Rev. Lett.},
  year      = {2022},
  month     = nov,
  volume    = {129},
  number    = {20},
  publisher = {American Physical Society (APS)},
  issn      = {1079-7114},
  doi       = {10.1103/physrevlett.129.204501},
  url       = {https://doi.org/10.1103/PhysRevLett.129.204501}
}

@article{MartinezCalvo2019,
  author    = {Martínez-Calvo, A. and Sevilla, A. and Peng, G. G. and Stone, H. A.},
  title     = {Start-up flow in shallow deformable microchannels},
  journal   = {J. Fluid Mech.},
  year      = {2019},
  month     = dec,
  volume    = {885},
  publisher = {Cambridge University Press (CUP)},
  issn      = {1469-7645},
  doi       = {10.1017/jfm.2019.994},
  url       = {https://doi.org/10.1017/jfm.2019.994}
}

@article{luo1995numerical,
  author    = {Luo, X. Y. and Pedley, T. J.},
  title     = {A numerical simulation of steady flow in a {2-D} collapsible channel},
  journal   = {J. Fluids Struct.},
  year      = {1995},
  month     = feb,
  volume    = {9},
  number    = {2},
  pages     = {149--174},
  publisher = {Elsevier BV},
  issn      = {0889-9746},
  doi       = {10.1006/jfls.1995.1008},
  url       = {https://doi.org/10.1006/jfls.1995.1008}
}

@article{peng2020viscous,
  author    = {Peng, G. G. and Lister, J. R.},
  title     = {Viscous flow under an elastic sheet},
  journal   = {J. Fluid Mech.},
  year      = {2020},
  month     = oct,
  volume    = {905},
  publisher = {Cambridge University Press (CUP)},
  issn      = {1469-7645},
  doi       = {10.1017/jfm.2020.745},
  url       = {https://doi.org/10.1017/jfm.2020.745}
}

@article{ducloue2017reopening,
  author    = {Ducloué, L. and Hazel, A. L. and Thompson, A. B. and Juel, A.},
  title     = {Reopening modes of a collapsed elasto-rigid channel},
  journal   = {J. Fluid Mech.},
  year      = {2017},
  month     = apr,
  volume    = {819},
  pages     = {121--146},
  publisher = {Cambridge University Press (CUP)},
  issn      = {1469-7645},
  doi       = {10.1017/jfm.2017.162},
  url       = {https://doi.org/10.1017/jfm.2017.162}
}

@article{li2023swelling,
  author    = {Li, H. and Retallick, A. and Juel, A. and Heil, M. and Pihler-Puzović, D.},
  title     = {Swelling-induced patterning in soft microchannels},
  journal   = {Soft Matter},
  year      = {2023},
  volume    = {19},
  number    = {42},
  pages     = {8203--8212},
  publisher = {Royal Society of Chemistry (RSC)},
  issn      = {1744-6848},
  doi       = {10.1039/d3sm01008b},
  url       = {https://doi.org/10.1039/d3sm01008b}
}

@ARTICLE{Pearce2018-pk,
  title     = "Finite indentation of highly curved elastic shells",
  author    = "Pearce, S. P. and King, J. R. and Steinbrecher, T. and Leubner-Metzger, G. and Everitt, N. M. and Holdsworth, M. J.",
  journal   = "Proc. Math. Phys. Eng. Sci.",
  publisher = "The Royal Society",
  volume    =  474,
  number    =  2209,
  pages     = "20170482",
  month     =  jan,
  year      =  2018,
  language  = "en"
}

\end{document}